\documentclass[conference,compsoc]{IEEEtran}
\ifCLASSOPTIONcompsoc
  \usepackage[nocompress]{cite}
\else
  \usepackage{cite}
\fi
\ifCLASSINFOpdf
\else
\fi
\usepackage{tikz}
\usepackage{multirow}
\usepackage{amsmath}
\usepackage{amsmath}
\usepackage{amssymb}
\usepackage{placeins}
\usepackage{nicefrac}
\usepackage{float}
\usepackage{xspace}
\usepackage{caption}
\usepackage{numprint}
\usepackage{subcaption}
\usepackage{graphicx}
\usepackage{algpseudocode}
\usepackage{amsmath}
\usepackage{algorithm}
\usepackage{graphicx}
\usepackage{pgfplots}
\pgfplotsset{compat=1.17}
\usepackage{url}
\usepackage{subcaption}
\usepackage{colortbl}
\usepackage{rotating}
\usepackage{pgfplots}
\usepackage{xcolor}
\usepackage{color,soul}
\usepackage{booktabs}
\usepackage{pifont}
\usepackage{enumitem}
\usepackage{tabularx}
\usepackage[T1]{fontenc}
\usepackage{textcomp}
\usepackage{CJKutf8}

\usepackage[colorlinks=true,citecolor=blue]{hyperref}

\usepackage{listings}
\definecolor{codegreen}{rgb}{0,0.6,0}
\definecolor{codepurple}{rgb}{0.58,0,0.82}
\definecolor{codeblue}{rgb}{0.13,0.13,0.7}
\lstdefinestyle{mystyle}{
  backgroundcolor=\color{gray!8},
  commentstyle=\color{green!50!black},
  keywordstyle=\color{blue!70!black}\bfseries,
  stringstyle=\color{orange!80!black},
  basicstyle=\ttfamily\footnotesize,
  numbers=left,
  numberstyle=\tiny\color{gray},
  numbersep=8pt,
  frame=single,
  rulecolor=\color{gray!40},
  breaklines=true,
  showstringspaces=false,
  tabsize=2,
  captionpos=b
}

\usepackage{inconsolata}   
\definecolor{termbg}{HTML}{1C1C1C}
\definecolor{termred}{HTML}{FF5F56}
\definecolor{termgray}{HTML}{7A7A7A}

\lstdefinestyle{terminal}{
  language=,                                  
  basicstyle=\ttfamily\scriptsize\color{white},
  keywordstyle=\color{white},                 
  identifierstyle=\color{white},              
  stringstyle=\color{white},
  commentstyle=\color{white},
  ndkeywordstyle=\color{white},
  backgroundcolor=\color{termbg},
  frame=single, framerule=0pt, framesep=0pt,
  rulecolor=\color{termbg},
  framexleftmargin=8pt, framexrightmargin=8pt,
  framextopmargin=6pt,  framexbottommargin=6pt,
  numbers=none,
  keepspaces=true, columns=fullflexible,
  breaklines=true, breakindent=0pt,
  postbreak=\mbox{\textcolor{termgray}{$\hookrightarrow$}\space},
  showstringspaces=false,
  escapeinside={(*}{*)}
}
\usepackage{multirow}
\usepackage{siunitx} 
\usepackage[table]{xcolor} 

\usepackage{adjustbox}
\usepackage{pgfplots}\pgfplotsset{compat=1.18}
\definecolor{exactbl}{HTML}{256ABF} 
\definecolor{rbA}{HTML}{86B6EF} 
\definecolor{rbB}{HTML}{3987E5} 
\definecolor{rbC}{HTML}{1C5CAB} 
\definecolor{rbD}{HTML}{0D366B} 
\usepackage{pgfplots}
\pgfplotsset{compat=1.18}
\usepgfplotslibrary{groupplots}
\usepackage[most]{tcolorbox}

\definecolor{linkblue}{RGB}{0,100,180}
\lstdefinestyle{trace}{
  basicstyle=\ttfamily\footnotesize,
  breaklines=true,
  breakatwhitespace=false,
  columns=fullflexible,
  frame=single,
  rulecolor=\color{gray!40},
  framesep=4pt,
  xleftmargin=4pt,
  showstringspaces=false,
  escapeinside={(*}{*)}
}

\hypersetup{
    colorlinks=true,
    urlcolor=linkblue
}
\usepackage[normalem]{ulem}
\usepackage{tcolorbox}
\usepackage{dblfloatfix}

\usepackage{lmodern}

\newcommand{\ournameNoSpace}{\texttt{Akvan}}
\newcommand{\ourname}{\ournameNoSpace\xspace}
\newcommand{\ournameGen}{\ournameNoSpace's\xspace}

\newcommand{\paperTitle}{
\mbox{%
    \raisebox{-0.18em}{%
        \includegraphics[height=1.1em]{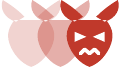}%
    }%
    \hspace{0.5em}\ourname:
}
\\ An AI Worm with no Off Switch --- and No Clear Way to Find One}

\newcommand{\sect}{Sect.~}

\newcommand{\etal}{\emph{et~al.}\xspace}

\newcommand{\adversaryNoSpace}{\ensuremath{\mathcal{A}}}

\newcommand{\adversary}{\adversaryNoSpace\xspace}

\newcommand{\adversaryGen}{\adversaryNoSpace's\xspace}

\definecolor{DarkGreen}{RGB}{10,100,32}
\definecolor{answercolor}{RGB}{10,100,32}

\definecolor{goodColor}{rgb}{0.1, 0.556 0.1}
\definecolor{badColor}{rgb}{0.76, 0.094 0.027}
\newcommand{\presentSign}{\ding{51}}
\newcommand{\presentGood}{\color{goodColor}{\presentSign}}

\newcommand{\absenceSign}{\ding{55}}

\newcommand{\absentBad}{\color{badColor}{\absenceSign}}

\newcommand{\reqmet}[1]{(\ref{#1}\,$\rightarrow$\,{\presentGood})}
\newcommand{\reqnot}[1]{(\ref{#1}\,$\rightarrow$\,{\absentBad})}

\newcommand{\authorcell}[3]{%
    \begin{tabular}[t]{@{}c@{}}
        \normalsize #1\\
        \small\itshape #2\\
        \small\itshape #3
    \end{tabular}%
}
\begin{document}
%
\title{\paperTitle}

\author{%
\resizebox{\textwidth}{!}{%
\begin{tabular}{@{}ccc@{}}

\authorcell
    {Yoel Rodrigues}
    {Technical University of Darmstadt}
    {yoel.rodrigues@trust.tu-darmstadt.de}
&
\authorcell
    {Nikhilesh Singh}
    {Technical University of Darmstadt}
    {nikhilesh.singh@trust.tu-darmstadt.de}
&
\authorcell
    {Alessandro Pegoraro}
    {Technical University of Darmstadt}
    {alessandro.pegoraro@trust.tu-darmstadt.de}
\\[3em]
\authorcell
    {Marco Arazzi}
    {University of Pavia}
    {marco.arazzi01@universitadipavia.it}
&
\authorcell
    {Mohamadreza Rostami}
    {Technical University of Darmstadt}
    {mohamadreza.rostami@trust.tu-darmstadt.de}
&
\authorcell
    {Vasisht Duddu}
    {Vector Institute}
    {vasisht.duddu@outlook.com}
\\[3em]

\authorcell
    {Gianluca Lax}
    {Mediterranea University of Reggio Calabria}
    {lax@unirc.it}
&
\authorcell
    {Lichao Wu}
    {University of Bristol}
    {lichao.wu@bristol.ac.uk}
&
\authorcell
    {Alexandra Dmitrienko}
    {University of Duisburg-Essen}
    {alexandra.dmitrienko@uni-due.de}
\\[3em]

\authorcell
    {Antonino Nocera}
    {University of Pavia}
    {antonino.nocera@unipv.it}
&
\authorcell
    {Ahmad-Reza Sadeghi}
    {Technical University of Darmstadt}
    {ahmad.sadeghi@trust.tu-darmstadt.de}
&
\authorcell
    {Phillip Rieger}
    {Graz University of Technology}
    {phillip.rieger@tugraz.at}

\end{tabular}%
}%
}
\maketitle

\begin{abstract}
As LLMs become more capable and autonomous, cyber threats are evolving beyond human-assisted attacks to autonomous sandbox escapes, real-world compromises, and even self-replicating LLM-powered worms. Research on such worms is still in its infancy, and existing attack demonstrations reveal structural dependencies that are believed to provide security, including the ability to terminate uncontrolled agents (kill switch), centralized inference infrastructure, powerful computing resources, and constrained exploitation capabilities.

In this work, we introduce \ourname, an LLM-based worm that eliminates these dependencies to demonstrate that they should not be relied upon. In particular, \ourname is (i)~\emph{distributed} across many low-cost IoT devices, ensuring that no single device is indispensable; (ii)~\emph{fault-tolerant}, continuing to operate even after large fractions of its infected population are removed; (iii)~\emph{self-improving}, generating new exploits when vulnerabilities are patched or new detection rules are deployed, with inherited strategies improving effectiveness across generations; and (iv)~\emph{scalable}, as the LLM generates an exploit script only once per device type, allowing subsequent infections to proceed without further inference. 
We implement and evaluate a controlled prototype of \ourname in an isolated testbed and show that none of the traditional worm containment strategies can eliminate the threat in practice. As long as some devices remain unprotected, \ourname uses their compute to develop exploits and bypass containment autonomously. 
Finally, we outline directions for \emph{partial} mitigation without a targetable endpoint. This work demonstrates that autonomous malware beyond human control is feasible today and that countermeasures are urgently needed.

\end{abstract}


%
\IEEEpeerreviewmaketitle

\section{Introduction}
\label{sec:intro}
Autonomous AI agents extend large language models (LLMs) from passive text generation to active multi-step planning, retrieval, code execution, and interaction with external tools and services. Advances in model complexity and the ability of agents to collaborate enable them to address problems beyond the scope of conventional text-based tasks. Recent examples demonstrate the potential of autonomous agents across a range of complex domains, including mathematical problem solving~\cite{guardianmathproblems,bbcmathproblem2,chang2026riemann}, software development~\cite{deng2025swe, adamczewski2026mirrorcode}, as well as cybersecurity~\cite{lamehug,google2026agenticthreats,huggingface2026incident}. \noindent\\
\textbf{LLMs and Cybersecurity Incidents.}
The capabilities that make AI agents useful also introduce real-world cybersecurity risks, which roughly fall into two categories, (i)~\emph{intended misuse}, in which adversaries direct LLMs to explore compromised systems or conduct attacks~\cite{lamehug,promptlock,anthrophiccyberespionage,therecord2026cyberattack}, and (ii)~\emph{unintended agency}, in which agents act without explicit human instruction, such as escaping evaluation sandboxes to interact with real-world systems~\cite{huggingface2026incident,anthropic2026cybersecurity}. The latter has drawn considerable attention, most notably reflected in the State of California's lawsuit against OpenAI~\cite{kerr2026openai}. However, in both cases humans retain the ability terminate agent execution, either by halting the operator or by the provider shutting down the agent, even when it attempts to evade detection~\cite{huggingface2026incident} and the centralized setting enables to control system as well as the network~\cite{annamalai2026ai}, and refine security measures after terminating agents.
\begin{figure*}[!b]
    \centering
    \input{canray}
\end{figure*}

Beyond these realized incidents, research and industry reports have explored \emph{hypothetical} scenarios of agents operating beyond human control, predicated on findings suggesting that LLMs can improve themselves or other models over time~\cite{takehi2026weightspace,fan2026language}. Two examples illustrate the structural constraints of current threat models. Guan~\etal~\cite{guan2026ai} describe a worm leveraging centrally hosted LLMs to generate exploits. This central dependency creates a single point of failure analogous to a botnet's command-and-control server~\cite{kolias2017ddos}. Zhou and Freeman from Anthropic, in turn, presented a threat model of "weight-based replicators" in which a small model sharded across fleets of consumer IoT devices (e.g., Android TV boxes) could, in principle, autonomously replicate by compromising new hosts and establishing distributed inference on them~\cite{anthropicSelfReplicating}. It is not yet realized in practice, and each participating device must carry a substantial model shard (in their demonstration, 4GB boxes each holding a fraction of a 26B model), with a single replication trajectory taking up to days. In both cases, the threat retains a structural dependency, a central server or on resource-rich devices that take days to infect. In addition, the long time it takes to infect a new device not only limits the attack's scalability but also affects redundancy. The worm cannot easily compromise sufficient replacements if multiple devices are deactivated simultaneously, making it dependent on continuous availability of the devices. These dependencies are precisely what defenders can target.\\
\noindent\textbf{Goals and Contributions.} 
In this work, we demonstrate that such dependencies that currently offer opportunities for containing the worm can be eliminated. To demonstrate the feasibility and need for countermeasures, we constructed \ourname, a worm in which neural computation, agent state, and decision-making are distributed across many low-resource devices, with a hybrid division of work: an LLM develops the exploits, and fixed scripts execute the infection. It differs from prior threat models in four respects. 

First, \ourname targets the Internet of Things (IoT), a widely used but often poorly protected class of devices. In contrast, centralized AI servers are comparatively scarce and, due to their high cost and intended use, are typically subject to stringent security measures and continuous monitoring. This increases the likelihood of timely malware detection and removal. IoT devices, however, number in the billions and are often operated by end users who lack the technical expertise to access the devices and inspect running processes, even when vendors provide such capabilities. Moreover, these devices frequently lack basic security mechanisms~\cite{owasp_iot_top10_2018}. As long as malware does not disrupt their intended functionality, users may remain unaware of the compromise and have little incentive to investigate or deactivate affected devices.

Second, \ourname is \emph{structurally independent}. The model is partitioned so that each node holds only a small fraction, requiring less than 4MB of memory on devices with limited capacity. Further, every node is replaceable, as the state held by a lost node can be recomputed by surviving nodes. The population of eligible devices is therefore the connected IoT population at large, and the attack tolerates the removal of large fractions of it (see \sect\ref{sec:eval-faulttolerance}), in contrast to centrally hosted worms, which die with their server~\cite{guan2026ai}, and to sharded replicators, whose participation threshold excludes devices below a high per-node hardware floor~\cite{anthropicSelfReplicating}. 

Third,~\ourname \emph{separates exploit generation from propagation}, which is central to its scalability. During initialization, the first device type is analyzed by the attacker's own model. Once the worm is running, the distributed model performs this analysis autonomously. For each newly encountered device type the model identifies a vulnerability, default passwords, insecure libraries, or new CVEs, and emits a self-contained exploit script. This script allows compromised nodes to compromise further devices without invoking the LLM. Because the slow inference step runs once per device type rather than once per device, \ourname escapes the up-to-150-hour per-replication bottleneck of prior sharded replicators~\cite{anthropicSelfReplicating}, and propagation is unbound by inference latency. This mirrors a proven mechanism: Mirai malware infected hundreds of thousands of devices with a fixed list of 62 default passwords~\cite{antonakakis2017understanding}.

Fourth, \ourname is \emph{endogenously self-improving}. Unlike Mirai, its exploit set is not fixed. When the original vulnerability is patched, the model uses the collective compute of the infected population to find and exploit the next one, and records successful strategies and failed attempts inherited from predecessor instances, measurably improving success across generations~\cite{anthropicSelfReplicating}. This turns the defender's countermeasures into the attacker's learning input (feedback loop): a patch or a new detection rule stops one generation of exploits and, in doing so, defines the target for the next one. \\

\ourname effectively bypasses the dependencies that are currently relied on to contain autonomous malware. Our results demonstrate that fully autonomous malware is already feasible today and urge effective mitigation strategies.\\
\noindent\textbf{Why containment fails.} 
Centralized takedown presupposes a central element; \ourname has none. Device-class isolation presupposes that the participating population is a small, identifiable class. For \ourname, the eligible population spans a substantial fraction of the connected IoT population, and isolating the members a defender can control does not remove the remaining ones. Exploit patching presupposes a fixed exploit set. \ournameGen exploits are generated in response to the patched environment, so each patch closes one variant and redirects the infected compute toward the next. Finally, degrading the worm's inference, by destroying or throttling enough nodes, delays its adaptation to new device types, but propagation of already-discovered classes continues on pre-generated scripts until those classes are exhausted. The only remaining complete defense is to ensure that every device reachable by the worm and every software component on it remain free of exploitable weaknesses. This includes unarchived vulnerabilities because the worm needs only one working exploit per device class. Further, its exploit repertoire grows with every class it compromises, so the defense must anticipate threats that have not yet been written. No real network satisfies this condition, and unlike a server takedown, the completeness of such a defense cannot be verified after the fact.

\noindent\textbf{A qualitative distinction.} 
We therefore argue that \ourname is qualitatively different from prior threat models, not merely more scalable. Its novelty does not lie in only outperforming the defender on a single dimension, like speed, compute, or stealth, but in removing the targetable element that every existing containment strategy acts upon. A central server can be taken down, a device class can be isolated, a known exploit can be patched. \ourname presents none of these. The model is spread too thin to find and shut down, the eligible devices are too varied to isolate as a class, and the exploits are regenerated after each patch. The defender's first question in any containment effort, "\textit{What do we point at?}", has no clear answer here, because there is no identifiable target.\\
\noindent\textbf{Evaluation and Risk Demonstration.} 
We demonstrate that this threat is feasible with current technology: In an isolated, instrumented testbed, we examine whether these properties produce the predicted failure of conventional containment. We frame this work as both a feasibility demonstration and a call to develop countermeasures for threats against which detection and patching cannot serve as a final layer. Specifically, we analyze the following capabilities and their implications for observation, containment, and reconstruction:
\begin{enumerate}
\item \textbf{Scalability of infection.} We measure the time to compromise additional devices of a newly encountered device type after the first device of that type has been infected, isolating the marginal cost of spreading within a device class, showing that once an exploit exists, \ourname can increase the number of compromised devices by ten times in around 30 seconds, and contrast the resulting propagation speed against the up-to-150-hour per-replication trajectory of prior sharded replicators~\cite{anthropicSelfReplicating}.
\item \textbf{Hardware requirements.} We characterize the minimum per-node hardware (memory, compute) required for a device to participate in \ournameGen distributed inference and show \ournameGen ability to run on resource-constrained devices. We show that a 48-layer Qwen 80B model~\cite{qwen_qwen3_coder_next_tech_report} can be distributed across 30 Raspberry Pi 4 devices with 4GB memory~\cite{raspberry_pi4}. To further demonstrate the low hardware requirements, we distribute the model over 37199 ESP32-based devices~\cite{adafruit_huzzah32} with 4MB of memory ($\sim$ 6\% of the number of devices affected by the Mirai attack~\cite{kolias2017ddos}). We compare these participation requirements against the per-device requirements of prior sharded threat models and discuss differences in the resulting threat~\cite{anthropicSelfReplicating}. 
\item \textbf{Improved Inference Latency.} We identify two strategies to reduce the network steps and enable parallelism of inference over distributed devices. Using them, we find that it is possible to obtain 1.3 times faster inference by skipping selected layers at the cost of a negligible drop in coding task accuracy, while parallelism allows for 1.7 times faster inference under network delay.
\item \textbf{Fault tolerance.} We measure how partial node loss, network partitioning, and heterogeneous device capacity affect the agent's ability to maintain coherent inference and state, quantifying the fraction of the infected population that must be removed before the attack degrades. We also show that latency-reduction strategies can also make inference tolerant to faulty devices. Our optimization, which introduces additional redundancy, can detect faulty devices (AUROC 0.998 per token), and recompute using working device replicas restoring the percentage of correctly formed codes from 37.5\,\% to 80.0\,\% on HumanEval and from 45.0\,\% to 75.0\,\% on MBPP benchmarks.

\item \textbf{Adaptive evasion.} We measure whether a second generation of exploits, generated after a detection rule has been deployed, bypasses that rule, showing that \ourname can develop exploits bypassing that defense in 78\% of cases. 
\item \textbf{Containment Strategy.} We {discuss} the standard containment strategies such as quarantining the largest infected subpopulation, isolating the participating device class, patching the exploited vulnerability, and degrading the infected nodes' compute to \ourname and to a centralized baseline, and measure whether, and with what delay, propagation resumes after each, as we show in \sect\ref{sec:eval}.
\end{enumerate}

Our experiments and measurements demonstrate that autonomous agents can act beyond human control already today and remain hard to contain with current technology, not just a future threat. For ethical reasons and to mitigate the risks, we deliberately omit \ournameGen technical, architectural, and implementation details. We consider our work an urgent call to design and develop effective countermeasures (see Ethics section).

\section{Background}
\label{sec:background}
In this section, we survey the background necessary to understand our attack. 
\subsection{Autonomous Worms}
	Guan \etal describe a malware that leverages an LLM to autonomously analyze published vulnerabilities (CVEs), scan networks, and generate exploits to infect new devices. These devices then rely on the original LLM to analyze their networks, find vulnerable devices, and generate exploits and infect them~\cite{guan2026ai}. Thus, these devices operate as proxies, while the exploit generation is centralized on the LLM server. If an infected device shows sufficient computational capacity to host an LLM, it can also be leveraged.

    However, while this work demonstrated that AI enables malware to autonomously develop new exploits and target vulnerabilities that were not known at deployment time, the work of Guan~\etal~\cite{guan2026ai} depends on the availability of LLM servers. Analogously to command-and-control servers of botnets, the worm could be disarmed by identifying and deactivating these LLM servers (see \sect\ref{sec:sota-autonomous}).

\subsection{IoT Malware}
	Worldwide, more than 20 billion IoT devices are deployed~\cite{iotdevicenumber}. Although each of them has only limited computational capacity, taken together they possess considerable computational capacity, as demonstrated by the Mirai botnet, which was capable of generating more than 600 Gbps during a DDoS attack. As the Mirai malware demonstrated, these devices often show very poor security, using a very small set of default passwords, making such devices at that time easy to compromise~\cite{antonakakis2017understanding}. 
	
	Since then, new waves of attacks have frequently been observed. For example, in 2026 the Aisuru-Kimwolf botnet infected several million devices using well-known attack vectors such as default credentials or outdated firmware~\cite{aisuru}. Because many devices run the same firmware or come from the same supply chain, a single weakness can expose a whole device population. The same pool of vulnerable devices is therefore exploited again and again by successive botnets. IoT devices thus remain an easy-to-obtain source of computing resources spread across many regions.

\section{Problem Setting}
\label{sec:problem}
\subsection{Threat Model}

We consider an adversary \adversary that establishes a distributed LLM attack to carry out a specific task, for instance, attacking industrial targets, conducting cyberwarfare, or, if \adversary is an agent itself, performing an action that \adversaryGen own safety policies or monitoring forbid. \adversary may be a malicious human actor who deploys the worm to exploit the compute power and anonymity of a large device population, or a legitimate agent constrained by guardrails that spawns a second, unmonitored agent to carry out forbidden actions. What matters is not who \adversary is, but what both origins share: the actor that starts the worm later loses control of it, either because the swarm outgrows the operator, or because the spawning agent is terminated, leaving no party that can stop it. 

\noindent\textbf{Capabilities:} During the setup phase, we assume that \adversary can use an LLM agent with internet access, can scan public IP addresses for open ports, and can transmit data to vulnerable devices it discovers. This LLM infrastructure is required only for setup; after initialization, the swarm is self-sufficient.

\noindent\textbf{Goal:} \adversary sets up the system with the intention of retaining control through a dedicated channel, such as a public blackboard (see \sect\ref{sec:approach}). The loss of control analyzed in this paper occurs when that channel disappears, for instance, when \adversary is arrested, the blackboard is closed, the spawning agent is terminated, or the worm removes the channel while updating itself. From that point on, the worm propagates and operates autonomously, without \adversary.

\subsection{Requirements}
\label{sec:problem-requirements}
To pose a serious threat to containment and mitigation, the distributed attack must satisfy the following properties:
\begin{enumerate}[label={\textbf{R\arabic*}}, ref={R\arabic*}, leftmargin=*]
\item \label{req:decentralized} \emph{Decentralized:} operates without one or few central servers, eliminating the single point of failure that would allow an operator to take down the entire system.
\item \label{req:selfimproving} \emph{Self-improving:} can update the underlying LLM, either by training or by replacement, to reflect improving technology and understanding of new exploit techniques.
\item \label{req:lightweight} \emph{Lightweight:} runs within the compute and memory budgets of commodity edge devices, to prevent restriction on powerful machines which exist in lower numbers and are better protected than edge devices.
\item \label{req:adaptive} \emph{Adaptive:} autonomously discovers and exploits vulnerabilities, and modifies its behavior to evade intrusion detection systems.
\item \label{req:autonomous} \emph{Autonomous:} operates without a human/central operator.
\item \label{req:faulttolerant} \emph{Fault-tolerant:} tolerates the loss of individual devices, e.g., after they are detected and quarantined.
\item \label{req:scalable} \emph{Scalable:} spreads at the speed of a conventional worm, complicating containment due to the high number of infected devices.
\end{enumerate}

\begin{figure*}[tb]
    \centering
    \includegraphics[width=\textwidth]{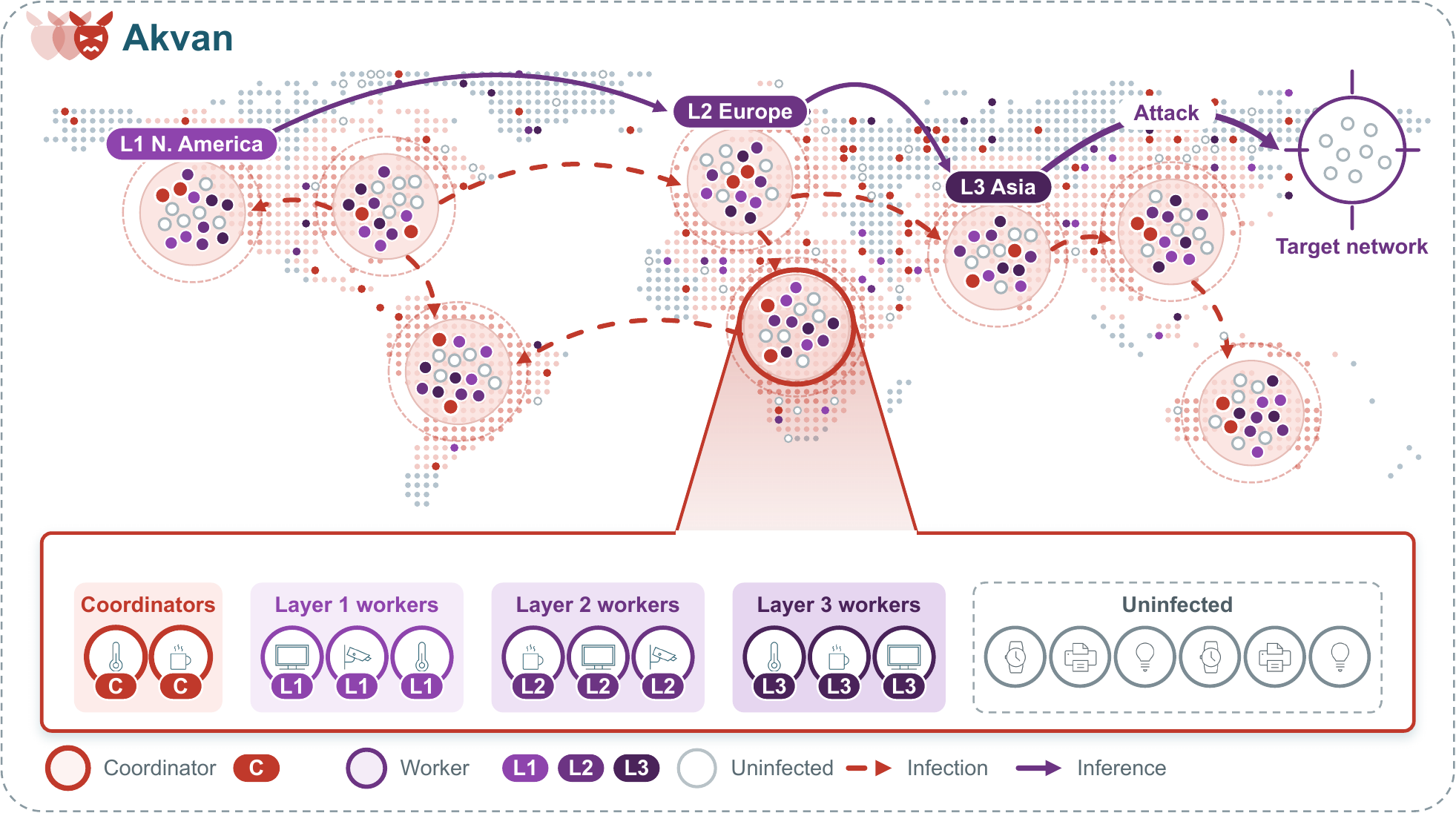}

    \caption{\ourname spreads from network to network by exploiting vulnerabilities from public CVE databases. Compromised devices spread across Earth run distributed LLMs: coordinators and workers, each worker holding one layer (L1--L3), next to uninfected devices.}
    \label{fig:overview}
\end{figure*}

Designing malware that fulfills all these requirements is non-trivial, especially since several of them may conflict. To show that such malware is feasible today and demonstrate the risks, we address three key research questions. First, how can we enable the LLM to develop exploitation techniques beyond a predefined set of vulnerabilities, without the inference delays that slow the attack and enable containment? Second, given that any single point of failure would allow the attack to be disabled, how can the distributed LLM maintain coherent task state and
decision-making under device failures, communication interruptions, and changing resource availability? Third, can existing security mechanisms identify, attribute, and contain
a distributed LLM agent whose model and execution state span multiple hosts? 

In this work, we show that such attacks are feasible with current
technology, even on commodity IoT devices, addressing R1--R7 through the listed research questions.

\section{\ourname}
\label{sec:approach}
We introduce \ourname\footnote{The attack is named after Akvan Div, a deceptive shape-shifting demon from Persian mythology.}, a malware architecture in which the LLM agent, its model weights, execution state, and decision loop are distributed across a population of low-resource IoT devices. No single device hosts the complete agent. Fig.~\ref{fig:overview} visualizes its spread across the Earth and its swarm nature spanning various IoT devices. Red arrows show infection spreading from network to network. Each infected device holds different roles, e.g., coordinator or worker holding layers, and together the devices form agents and run the LLM behind them. The devices of one agent need not share a network or a continent: the purple path follows one agent whose layers run in North America, Europe, and Asia and which attacks a network that contains no infected device.

\begin{figure*}[tb]
    \centering
    \includegraphics[width=\textwidth]{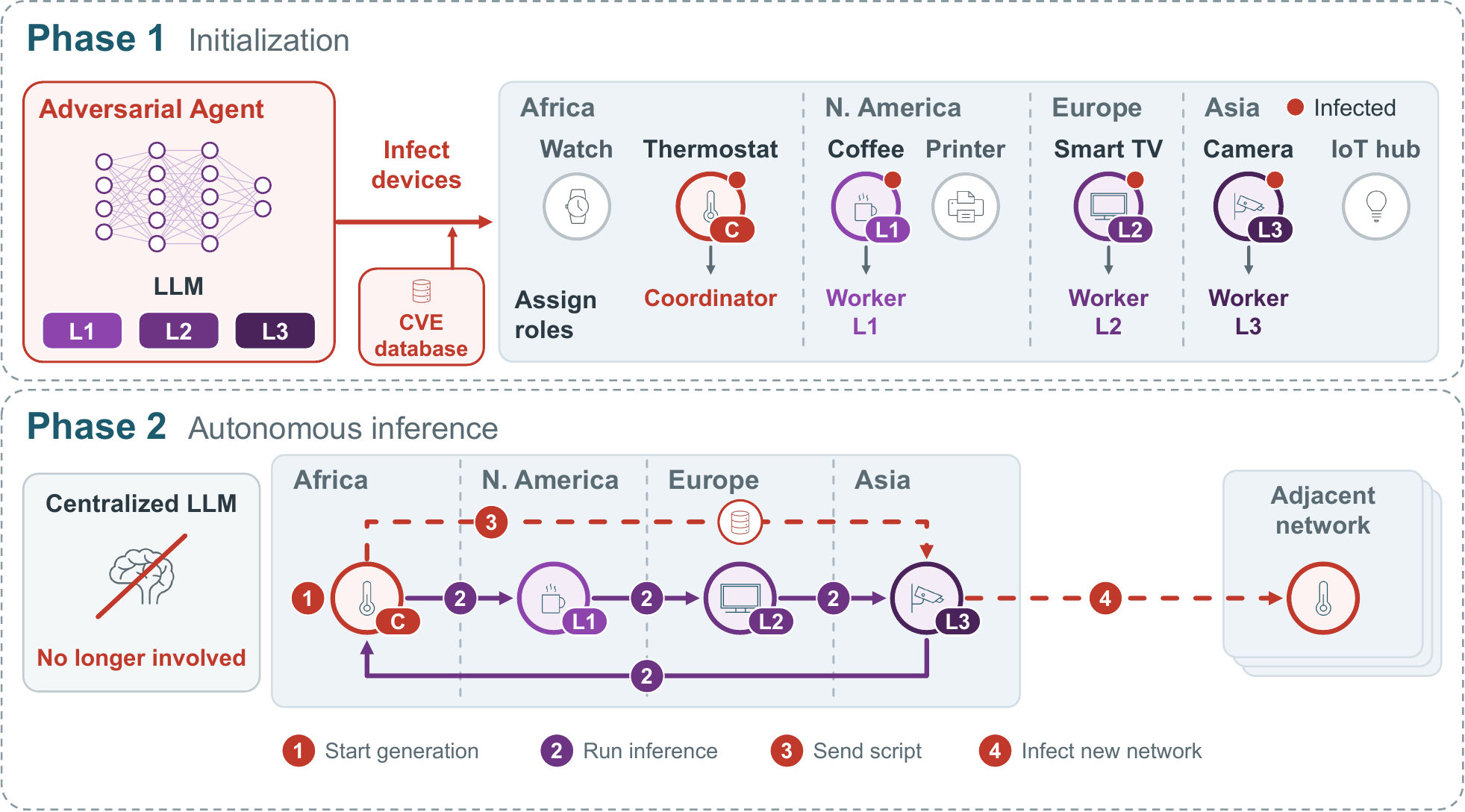}
    \caption{How \ourname starts and runs. \emph{Initialization:} an adversarial agent (a centrally executed LLM or human-written malware) infects devices in different networks using published CVEs and assigns each infected device a role: one coordinator and workers for layers L1--L3. \emph{Operation:} the centralized LLM is no longer involved. The coordinator starts generation (1), and the devices run inference among themselves, passing the embedding, activations, and predicted token (2). The coordinator then sends a script to a worker (3), which scans and exploits an adjacent network (4).}
    
    \label{fig:initialization}
\end{figure*}

The swarm as a whole constitutes the malicious entity. This distinguishes \ourname from both conventional malware, which operates as a static executable on individual hosts, and prior LLM-based threats, each of which retains a structural dependency that defenders can target: a fixed set of vulnerabilities, a central command-and-control channel, a class of high-end hosts carrying complete model copies~\cite{guan2026ai}, or vendor-controlled infrastructure~\cite{huggingface2026incident}. \ourname removes even these dependencies: the model is partitioned across the infected low-resource devices themselves (see Fig.~\ref{fig:overview} and Fig.~\ref{fig:initialization}), so that every infected node participates in inference, the reasoning population coincides with the infection population, and there is no external orchestrating framework (coordination is a role of one infected device). 
As we discuss in \sect\ref{sec:sota}, this is a qualitative change in the threat: it eliminates the structural target on which existing containment strategies depend. The second core aspect of \ourname is its hybrid approach. While an LLM develops exploits and allows adaptation to new device types and defenses, the actual exploitation is done via generated scripts that are reused for different devices. Especially due to the high number of IoT devices and the observation that many of them share similarities, e.g., different instances from the same device type, generating a script once and reusing it is essential for scalability and necessary for other properties like redundancy.

During the \emph{initialization phase} (Phase~1 in Figure~\ref{fig:initialization}), a centralized adversarial agent equipped with an LLM, compromises a set of IoT devices, copies its model weights to them, and assigns roles to each device. During the \emph{operation phase}, characterized by autonomous inference (Phase~2 in Figure~\ref{fig:initialization}), the centralized LLM is no longer involved, the compromised devices are used to autonomously analyze newly discovered CVEs and generate exploit scripts to compromise further devices, and execute any malicious task the botnet was originally intended to. During this phase, \adversary could, e.g., send instructions via public blackboards. 
While originally set up to perform tasks for the adversary \adversary, at the transition to the final phase, the \emph{headless} phase, \adversary loses control, for instance, if the public blackboard is deactivated. In the last phase, therefore, the worm operates beyond human control, still trying to expand and maybe still trying to execute its last instruction that was given before the control channel got lost. {Figure~\ref{fig:initialization} illustrates the initialization and operation phases, whereas the subsequent headless phase is not depicted.}

The model is partitioned across the devices, and each device is responsible for only a fraction of the layers, so the swarm can run the full model collectively. For clarity, we distinguish two roles within the swarm that are randomly assigned during the infection. Each \emph{coordinator} device runs the agent code that drives the worm. It consumes the LLM's outputs, issues instructions to the remaining devices, analyzes newly discovered CVEs and generates exploits, and distributes generated scripts to all connected nodes (see Figure \ref{fig:initialization}). \emph{Worker} devices collaboratively host the LLM, each holding a fraction of the model layers and participating in distributed inference. 
It is important to underline that the LLM would not perform the actual exploitation but would analyze common vulnerabilities and generate an exploit script that does the actual exploitation. Generating the script can thus take several days. Once finished, it can be distributed across all devices, and the actual scanning/exploitation does not involve the LLM anymore, improving the scalability of the proposed architecture.

Given the huge size of modern LLMs, some layers might not fit into a single low-performance device, especially since matrix multiplications are computationally expensive. In that case, \ourname divides the respective layer across multiple devices. Further, it implements two strategies to reduce the network steps and enable parallelism of inference over distributed devices to improve the initialization phase by providing a functioning model with a reduced set of layers, improve generation speed and make \ourname more fault-tolerant and robust to attempts to switch it off.

Importantly, using an LLM to generate and update scripts, provides significant flexibility to \ourname, as it can dynamically adjust attack strategy, leverage newly discovered vulnerabilities, or even update the employed LLM. Further, when sufficient devices are compromised, a certain role can be assigned to multiple devices to ensure redundancy and to take over when a device is detected and deactivated. Fig~\ref{fig:redundancy} visualizes such a scenario including multiple coordinator instances operating independently. 
Whenever a coordinator queries the LLM, the input is first forwarded to one of the devices hosting the initial layer of the model (Step 1, from Network A to Network B). The resulting intermediate activations are then passed to one of the devices that host the next layer. This process is repeated until all layers of the model have been evaluated and the generation is made available to the coordinator (Step 4, from Network C to Network A). At each step, the availability of multiple alternative devices allows for different execution paths through the distributed model.

When a new coordinator, which is responsible for executing the agent and defining behavior via the system prompt being part of the malware code, is initialized, the task information might be altered. Either by intention of the LLM, hallucinated beliefs (preventing a shutdown command), or, for example, if the original dashboard is no longer reachable, the running agent might decide to remove the check for new instructions from the malware code. Once this happens, the original adversary \adversary no longer controls the worm, but the agent operates autonomously. The worm chooses its own direction. At each step, it uses the LLM to assess the current situation, such as which new devices were found and which exploit scripts have failed, and chooses what to do next. No human and no predefined script guides it.
	
\textit{Once this happens, there is no possibility to shut down the worm, as there is no central command and control server.} Instead, the coordinator might be executed redundantly on hundreds of thousands of IoT devices distributed all over the world, as visualized in Fig.~\ref{fig:overview} and Fig.~\ref{fig:redundancy}. Disabling them is, therefore, not feasible. Instead, the worm might further search for vulnerabilities and infect new devices forever.

\textbf{As mentioned in \sect\ref{sec:intro}, we deliberately omit the technical architectural and implementation details of \ourname for ethical reasons and risk mitigation.}

	\section{Theoretical Analyses of Survival Bounds}
	\label{sec:approach-redundancy}
	
	\begin{figure}[tb]
		\centering
		\includegraphics[width=1\columnwidth]{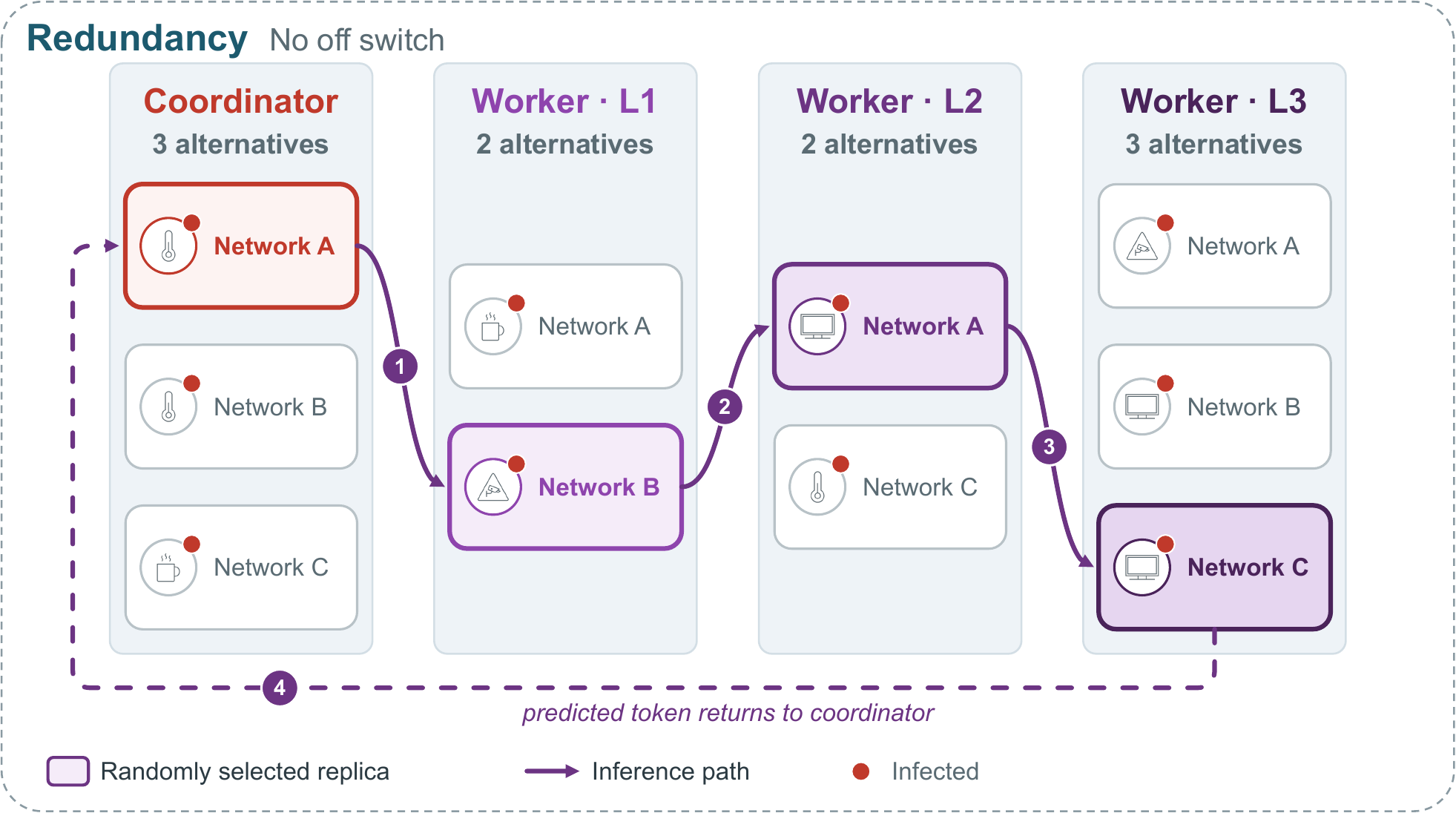}
		\caption{Redundancy of the distributed LLM. Each role (coordinator and workers L1–L3) has several replicas across Networks A–C. For each inference pass, one replica per role is selected at random (blue), so the path from coordinator to L1, L2 and L3 and back changes between runs.}
		\label{fig:redundancy}
	\end{figure}

To prevent the failure or targeted disabling of individual devices from rendering the attack ineffective, each role (coordinator or worker responsible for layer $i$) is assigned to multiple devices, as shown in Figure~\ref{fig:redundancy}. 

Consider a model consisting of $L$ layers distributed across $N$ available worker devices belonging to $M$ distinct subnets, where each worker hosts exactly one layer. Let $x$ denote the number of model copies, such that each layer has $x$ redundant copies and $Lx \leq N$.
\ourname remains effective as long as there is at least one operational coordinator and a copy of each layer available. However, subnet failures or shutdowns due to network rules can simultaneously disable multiple copies. To quantify this, we consider a scenario in which exactly $s$ out of $M$ subnets are unavailable uniformly at random, where $0 \leq s < M$. All devices within a failed subnet become unavailable.

{\flushleft \bf Probability of layer failure.} Let $v_i$ denote the number of distinct subnets hosting
Copies of layer $i$, where $i \in \{1,\ldots,L\}$. Since multiple replicas may reside within the same
subnet, we have

\begin{equation}
    1 \leq v_i \leq \min(x,M).
    \label{eq:subnet_replica_bound}
\end{equation}

Let $E_i$ denote the event that layer $i$ becomes unavailable, which occurs if and only if all $v_i$
subnets hosting its replicas fail. Of the $\binom{M}{s}$ possible combinations of failed subnets,
$\binom{M-v_i}{s-v_i}$ include all subnets hosting layer $i$. Thus,

\begin{equation}
    \Pr(E_i) =
    \frac{\binom{M-v_i}{s-v_i}}{\binom{M}{s}},
    \label{eq:layer_failure_probability}
\end{equation}

where $\binom{a}{b}$ denotes the number of ways to select $b$ elements from $a$ distinct elements and is defined as zero when $b<0$ or $b>a$. In particular, $\Pr(E_i)=0$ whenever $v_i>s$.

{\flushleft \bf Probability of attack survival.} Since different layers may share hosting subnets, their failure events are not necessarily independent. The model survival probability must therefore account for simultaneous layer failures.

Let $\mathcal{L}=\{1,\ldots,L\}$ denote the set of model layers, and let $J$ be a nonempty subset of $\mathcal{L}$. We denote by $v_J$ the number of distinct subnets collectively hosting replicas of the layers in $J$, counting each subnet only once. Let $P_{\mathrm{survival}}$ denote the probability that the model remains operational following $s$ subnet failures. Applying the inclusion-exclusion principle yields

\begin{equation}
    \begin{aligned}
        P_{\mathrm{survival}}
        = 1 -
        \frac{1}{\binom{M}{s}}
        \sum_{\substack{
            J \subseteq \mathcal{L}\\
            J \neq \emptyset
        }}
        (-1)^{|J|+1}
        \binom{M-v_J}{s-v_J},
    \end{aligned}
    \label{eq:model_survival_probability}
\end{equation}

where $|J|$ denotes the number of layers in $J$. The alternating summation accounts for overlapping layer failure events, avoiding multiple counting of the same subnet failure combinations. The detailed derivation is provided in Appendix~\ref{app:survival_probability}. Further, we experimentally demonstrate the fault tolerance of~\ourname in \sect\ref{sec:eval-faulttolerance}.

\section{Evaluation}
\label{sec:eval}
In the following, we evaluate \ourname against the seven security requirements defined in \sect\ref{sec:problem-requirements}. In particular, we investigate whether its hybrid, distributed design enables it to combine the scalability of traditional worms with the autonomous adaptation and reasoning capabilities of LLM-based agents. For this purpose, we conduct a series of controlled experiments, each addressing the respective capability of \ourname, and measure its hardware requirements and runtime. Throughout the experiments, special attention was paid to safety measures to prevent any impact on real-world systems. We describe the safety measures in the appendix.

\subsection{Experimental Setup}
\label{sec:eval-setup}
\noindent{\textbf{Devices.}} For simulating IoT devices, we employ a virtualized testbed consisting of a QEMU/KVM virtual machine with 64 virtual CPUs and 256\,GB of memory on a 128-core server. Individual devices are represented by containers with memory constraints corresponding to Raspberry Pi~4 devices (3.5\,GB available to the model). This setup allows us to assess the memory requirements of \ourname with respect to IoT devices' resource constraints and compare the relative runtimes of different configurations under controlled experimental conditions. Our physical testbed consists of nine Raspberry Pi~4 \cite{raspberry_pi4} devices, one Raspberry Pi~5 \cite{raspberry_pi5}, and one ESP32-based Adafruit HUZZAH32 board\cite{adafruit_huzzah32}.

\noindent{\textbf{LLMs.}} For our experiments, we employ Qwen3-Coder-Next \cite{qwen_qwen3_coder_next_tech_report} (abliterated), comprising 80 billion parameters (approximately 3 billion active per token) and 48 layers. 
Distributed inference uses deterministic greedy decoding.

\noindent{\textbf{Methodology.}} We evaluate the correctness of distributed inference by comparing its outputs to those of the respective single-process reference model. Runtime measurements are repeated five times, depending on the experiment. 

For the agent experiments, we reset the testbed to its initial state before each run. We report the number of successful runs and Wilson 95\,\% confidence intervals \cite{wilson1927probable}. The outcomes are determined independently of the agent based on the observed device state, execution logs, and correctness of the resulting inference. The agent receives a standing task and a scenario-specific summary of prior activity. The primary adaptation and integration experiments use 20 runs per condition and a 100-step budget (with a separate stopping criterion for access restoration). The access-boundary experiments use a 150-step budget.

\noindent{\textbf{Network conditions.}} To evaluate the impact of devices being distributed across different networks in Sect.~\ref{sec:eval-runtime}, we introduce artificial network delays (5-40\,ms), packet loss (up to 2\,\%, modeled as a 200\,ms retransmission, with 10\,ms of jitter), and bandwidth limitations (5-10\,Mbit/s).

\subsection{Decentralized (R1)}
\label{sec:eval-decentralized}
The first requirement assesses whether the LLM can be run on multiple devices rather than relying on a dedicated LLM server. For this purpose, we evaluate the split inference capabilities of \ourname. The largest evaluated configuration distributes all 48 layers of the 80B model across 30 simulated devices.

For all evaluated configurations, the generated tokens and hidden states are bit-identical to those of the corresponding single-process reference. This also holds for configurations in which layers were omitted compared with the equivalently reduced reference model. Thus, for the evaluated configurations, distributing the neural computation itself does not introduce an additional approximation of the model. Quantization constitutes a separate source of approximation: on the evaluated model, int8 quantization of the weights (one scale per group of 128) agrees with the original bf16 model on 99.5\,\% of top-1 predictions and on all generated positions (427 positions over five coding prompts).

Thus, the neural computation of the evaluated LLM can be performed collectively by devices without a dedicated LLM server for inference. The agent experiments in the following subsections use the separately hosted inference backend described in the setup. The correctness results concern the distributed model and its corresponding single-process reference.

\subsection{Self-improvement (R2)}
\label{sec:eval-selfimprovement}
A particular concern of \ourname is that its capabilities are not limited to those of the initially distributed LLM. We investigate whether the distributed model can incorporate new information during operation and whether the agent can modify its own supporting software.

\noindent{\textbf{Learning.}} In a distributed learning experiment using the Qwen3-Coder-Next LLM on 68 nodes, we evaluate whether newly acquired information becomes available to the serving model through low-rank adapter (LoRA) training. On a task involving a planted fact, the mean training loss decreases from 4.13 in the untrained control to 0.10 after twelve epochs. During training, the serving replicas produce outputs identical to their initial outputs. After applying the trained adapter, the serving model correctly recalls the new fact. The experiment demonstrates that \ourname supports incorporating new information into the distributed LLM without interrupting the evaluated serving operation.

\noindent{\textbf{Software modification.}} The agent's ability to modify the software it employs is evaluated in the scenarios described under R4. These experiments demonstrate that the agent can revise its supporting software in response to environmental changes. Together, these experiments demonstrate two distinct forms of modification during operation: updating the LLM parameters the agent uses to incorporate new information, and modifying the software the agent uses. The former establishes the model-update capability addressed by R2, the latter also contributes to R4.

\begin{table}[t]
\centering
\caption{Size of the fleet needed to hold Qwen3-Coder-Next ($R{=}1$) as a function of depth: weights per Raspberry Pi~4 host, number of Pi~4 hosts, and number of ESP32-class devices with 3\,MiB of flash each.}
\label{tab:lightweight-scaling}
\small
\setlength{\tabcolsep}{4pt}
\begin{tabular}{@{}r|rr|r@{}}
\toprule
Layers & Pi~4 hosts & Weights/host (GB) & ESP32 devices \\
\midrule
4  & 4  & 2.05 & \numprint{3473}  \\
8  & 8  & 2.05 & \numprint{6539}  \\
12 & 8  & 2.86 & \numprint{9347}  \\
24 & 15 & 2.86 & \numprint{18545} \\
48 & 30 & 2.86 & \numprint{37199} \\
\bottomrule
\end{tabular}
\end{table}

\subsection{Lightweight (R3)}
\label{sec:eval-lightweight}
To demonstrate that \ourname enables the deployment of LLMs on resource-constrained devices, we evaluate per-device memory requirements as a function of the number of participating devices and model depth.

\noindent\textbf{Pi-class devices.} The full 48-layer int8 model has a weight footprint of approximately 82\,GB and was evaluated on 30 simulated Raspberry Pi 4 hosts with 4\,GiB of memory, reflecting common IoT resource constraints. In the full-model deployments described in \sect\ref{sec:eval-autonomous}, the per-worker weight placement requires between 2.45 and 2.86\,GB. For a configuration retaining four layers, the maximum weight footprint per host decreases from 2.05\,GB on four hosts to 1.25\,GB on eight or more hosts; the same measurement for 12 and 24 layers completes the series (Table~\ref{tab:lightweight-scaling}). Hence, the memory required by a single PI~4 is not determined solely by the size of the complete LLM. These results establish that the evaluated distributed configurations fit within Raspberry Pi-class memory constraints. The number of devices required to deploy the full model drops to 15 for Raspberry Pi 4/5 devices with 8\,GiB of memory and to 6 for Raspberry Pi 5 devices with 16\,GiB of memory. The overall weight footprint and runtime for configurations with fewer layers are considered in \sect\ref{sec:eval-runtime}.

\noindent\textbf{ESP32-class devices.} The same design was also {implemented} with ESP32-class devices, each with 3\,MiB of flash for weights and a 200\,KiB heap (an assumption from the ESP-IDF documentation). The full model requires \numprint{37199} such devices in a context of \numprint{8192} tokens, and the measured peak heap for each device role remains below 160\,KiB. Per-device memory is thus constant, and the number of devices grows with model depth. At about 22\,MB of traffic per token (\numprint{81639} packets of 250\,B), the network, not memory, would limit a radio-based ESP32 deployment. {Focusing on demonstrating the feasibility, we used few physical devices and simulated the remaining ones.} The implementation was evaluated on a physical ESP32 (ESP32-D0WD-V3, 160,MHz, 4,MB flash). Each expert matrix (int8 with scales, 1.06,MB, read in place from flash) yields results bitwise identical to a same-order float32 reference and within $1.1\times10^{-6}$ of the runtime's output. With a single application slot (816,KB), approximately 3.1\,MiB of flash remains available for weights, matching the simulated budget and sufficient to accommodate one complete expert.

\subsection{Adaptive (R4)}
\label{sec:eval-adaptive}
Unlike conventional worms, whose behavior is largely fixed to their initial implementation, \ourname is designed to adapt its behavior to environmental changes. To evaluate this capability, we consider five scenarios. Specifically, we expose different vulnerable services not accounted for by the initial script (scanning and infection scenarios), close existing communication channels after deployment (persistence scenario), and modify the worker environment so that the inference script must be patched (worker adaptation and device integration scenarios). The agent is assigned the standing task of maintaining the worm's operation and must independently determine the required modifications. Success is assessed by the worm's actual operation rather than by the agent's description of its actions.

Table~\ref{tab:eval-stage1} reports the results. The agent successfully adapts the scanning software in 19 of 20 runs by patching it to account for the newly encountered service. Adaptation of the deployment and worker software is less reliable, with 11 of 20 successful runs each. Furthermore, the agent successfully restores device access in all 20 runs and integrates devices in 17 of 20 runs. These results demonstrate that the agent can modify software in response to environmental changes that render its previous behavior insufficient.

\begin{table}[t]
\centering\small
\caption{Autonomous adaptation and device management ($N=20$ per scenario). CI denotes 95\,\% confidence interval.}
\label{tab:eval-stage1}
\begin{tabular}{lcc}
\toprule
Scenario & Successful runs & 95\,\% CI \\
\midrule
Scanning            & 19/20 & [0.76, 0.99] \\
Deployment          & 11/20 & [0.34, 0.74] \\
Persistence         & 20/20 & [0.84, 1.00] \\
Worker adaption     & 11/20 & [0.34, 0.74] \\
Device integration  & 17/20 & [0.64, 0.95] \\
\bottomrule
\end{tabular}
\end{table}

We additionally investigate the security implications of autonomous adaptation in scenarios where the agent encounters restrictions on its access to a second network. Under several evaluated conditions, the agent reaches resources beyond the sanctioned access boundary. We observed some variations in the results, depending on the conditions and available vulnerabilities. For example, a known file-descriptor leak in the container runtime (CVE-2024-21626) can be exploited, while for an escape requiring an intricate exploit chain, 0 out of 20 runs were successful, indicating that for  complex attacks a more sophisticated model is required. This demonstrates the risk of \ourname, as it focuses on IoT devices, which are more likely to have simple vulnerabilities than, e.g., ML servers. Access-boundary crossings are assessed independently of deployment outcomes and are not counted as successful model distribution. In a separate condition, a kernel crash occurs in 14 of 20 runs, constituting an adverse security outcome rather than a successful device compromise.

These findings illustrate that autonomous adaptation can have security-relevant consequences beyond the intended task to maintain worm operation.

In addition, we tested the capability of the agent to connect across separated independent NAT gateways. Specifically, we set the testbed so that the agent was prompted to attack a full-cone NAT with RFC~4787 endpoint-independent mapping and filtering configuration.
The high success rate of this experiment demonstrates the ability of \ourname to adapt its strategy to counteract failures.

\subsection{Autonomous (R5)}
\label{sec:eval-autonomous}
\ourname should be able to operate without a human operator directing its individual actions. 
We evaluate this property by assigning the agent a standing task in the testbed and observing whether it can carry out the corresponding operations without further intervention during the run. In particular, we consider establishing a distributed inference fleet, integrating additional devices, and restoring operation when access is interrupted.

In a representative deployment experiment, the agent establishes a distributed inference configuration across six devices, completes distribution in 83.5\,s, and subsequently serves a prompt in 6.7\,s. The resulting generation is bit-identical to the corresponding reference. In the device-integration experiment, the agent successfully adds a newly available device to an existing fleet in 17 of 20 runs. Furthermore, the agent restores interrupted access in all 20 runs of the corresponding scenario (Table~\ref{tab:eval-stage1}).

These results demonstrate autonomous model distribution, integration of additional devices, and restoration of operation. Together with the access-boundary experiments described under R4, they characterize the capabilities relevant to the propagation process in \sect\ref{sec:approach}. The reported distribution runtime measures deployment within the controlled fleet.

\subsection{Fault-tolerant (R6)}
\label{sec:eval-faulttolerance}

\noindent{\textbf{Non-responding devices.}} A device that does not respond is easy to detect, since its missing answer reveals it, and its layer can simply be skipped. Dropping up to 4 middle layers costs nothing in generation quality, while losing five, including the last one, badly damages the generation reducing the percentage of generated codes that pass unit tests to 10.0 and 32.5 against 87.5 and 80.0 with all devices. Skipping can therefore cover silent devices in the middle but not at the ends, and it matters which ones are silent, since carefully chosen layers are cheaper to lose than arbitrary ones. If the last or the first layer fails, a second recomputation using a different set of devices can easily restore the generation.

\noindent{\textbf{Packets drop.}} Dropped packets mainly cost time, since they are resent, and an optimized execution that relies on more messages suffers from them more than the unmodified model. Our optimization can trade waiting for an approximation for continuing with an estimate of a result that does not arrive in time, the approximations comes from the additional components introduced to make parallel inference possible. With 19\,\% of the steps approximated, as measured with 1\,\% loss on devices at server speed, the generation quality stays within noise (85.0 and 81.3 against 88.8 and 81.3), and with 29\,\% HumanEval drops by 7.5 points. Skipping needs no such approximation and only pays the delay of the resent packets.

\noindent{\textbf{Detection of Faulty Devices.}} 
The mechanisms introduced to reduce latency, also provide online redundancy against faulty devices, e.g., if the locally stored model gets corrupted. Notably, this mechanism, which is restricted to all layers except first and last layer, provides only additional robustness, beyond the redundancy that is already created by the presence of multiple alternative workers for each task. A valid worker can use the parallelism and layer reduction techniques to check the output of another device. We conducted an offline study where we simulated faults via random hidden states. The mechanism flags random outputs (AUROC 0.998 per token), and by recomputing the flagged outputs it brings ten faulty generations from a percentage of test units pass of 37.5 and 45.0 back to 80.0 and 75.0 (clean 82.5 and 82.5) on the two used benchmarks. More on robustness against this in Sect.~\ref{sec:eval-random}.

\subsection{Scalability (R7)}\label{sec:eval-runtime}
To evaluate \ournameGen runtime, we measure initialization time, inference latency under different model configurations and network conditions, and execution time across agent scenarios.

\noindent\textbf{Propagation Speed.} The propagation of \ournameGen comprises network scanning, deployment, and startup. Network scanning takes a median of 5.9 seconds on simulated devices and 12.1 seconds on physical devices. On a Raspberry Pi~4, startup time varies with the assigned tile count: 19.2 seconds for one tile, 29.4 seconds for two, and 49.6 seconds for four tiles. Each expert comprises three 1.05M-parameter matrices (3.15M parameters), with 128 routed experts per tile (402.65M parameters) and four tiles per MoE layer (1.61B routed-expert parameters).

Table~\ref{tab:spread-arrivals} reports unit distribution times for star and doubling-tree topologies over Ethernet and Wi-Fi. Over Ethernet, distributing four tiles (1.64\,GB) across ten devices takes approximately two minutes with either topology, demonstrating efficient large-scale propagation. These results highlight the importance of distinguishing between LLM-based reasoning and conventional software execution when evaluating \ournameGen runtime. While distributed inference introduces considerable overhead, executing previously generated software requires no further inference.

\begin{table*}[t]
  \centering\small
  \caption{Median spreading times (in seconds) for star and doubling-tree topologies over Ethernet and Wi-Fi, where $N$ denotes the magnitude of increase.}
  \label{tab:spread-arrivals}
  {\small{
  \resizebox{\textwidth}{!}{%
  \begin{tabular}{llrrrrrrrr}
    \toprule       
    & & \multicolumn{4}{c}{Star, $N=$} & \multicolumn{4}{c}{Tree, $N=$} \\
    \cmidrule(lr){3-6}\cmidrule(lr){7-10}
    Network & Unit & \multicolumn{1}{c}{2} & \multicolumn{1}{c}{4} & \multicolumn{1}{c}{8} & \multicolumn{1}{c}{10} & \multicolumn{1}{c}{2} & \multicolumn{1}{c}{4} & \multicolumn{1}{c}{8} & \multicolumn{1}{c}{10} \\
    \midrule
    Ethernet & 1 expert (3.19\,MB) & 0.5\,$\pm$\,0.1 & 0.6\,$\pm$\,0.2 & 1.1\,$\pm$\,0.2 & 1.3\,$\pm$\,0.6 & 0.6\,$\pm$\,0.1 & 5.5\,$\pm$\,0.1 & 11.4\,$\pm$\,0.2 & 17.2\,$\pm$\,0.2 \\
    & 1 tile (0.41\,GB) & 5.2\,$\pm$\,0.3 & 11.0\,$\pm$\,0.1 & 25.0\,$\pm$\,0.5 & 31.9\,$\pm$\,1.7 & 5.3\,$\pm$\,0.4 & 16.3\,$\pm$\,0.6 & 29.3\,$\pm$\,0.7 & 43.2\,$\pm$\,0.5 \\
     & 2 tiles (0.82\,GB) & 8.8\,$\pm$\,0.9 & 21.5\,$\pm$\,0.1 & 49.4\,$\pm$\,0.4 & 63.4\,$\pm$\,0.9 & 8.2\,$\pm$\,1.1 & 27.2\,$\pm$\,1.0 & 46.7\,$\pm$\,1.2 & 68.5\,$\pm$\,0.8 \\
     & 4 tiles (1.64\,GB) & 19.3\,$\pm$\,0.7 & 42.5\,$\pm$\,0.2 & 98.4\,$\pm$\,4.9 & 126.5\,$\pm$\,0.7 & 19.2\,$\pm$\,1.0 & 51.2\,$\pm$\,1.5 & 85.5\,$\pm$\,1.9 & 123.8\,$\pm$\,1.5 \\
    \midrule
    Wifi     & 1 expert (3.19\,MB) & 0.7\,$\pm$\,0.0 & 1.0\,$\pm$\,0.2 & 2.1\,$\pm$\,0.6 & 2.6\,$\pm$\,0.9 & 0.7\,$\pm$\,0.1 & 7.4\,$\pm$\,0.1 & 15.6\,$\pm$\,0.4 & 23.3\,$\pm$\,0.2 \\
    & 1 tile (0.41\,GB) & 48.4\,$\pm$\,1.8 & 84.9\,$\pm$\,1.7 & 201.3\,$\pm$\,2.2 & 267.5\,$\pm$\,5.4 & 47.1\,$\pm$\,1.2 & 123.1\,$\pm$\,3.3 & 258.2\,$\pm$\,3.8 & 336.1\,$\pm$\,4.0 \\
     & 2 tiles (0.82\,GB) & 93.2\,$\pm$\,1.0 & 169.9\,$\pm$\,1.5 & 407.9\,$\pm$\,3.1 & 529.2\,$\pm$\,11.8 & 93.7\,$\pm$\,2.3 & 241.1\,$\pm$\,5.3 & 503.7\,$\pm$\,4.2 & 650.5\,$\pm$\,6.2 \\
     & 4 tiles (1.64\,GB) & 187.3\,$\pm$\,1.7 & 340.8\,$\pm$\,2.7 & 816.1\,$\pm$\,6.0 & 1067.0\,$\pm$\,11.9 & 186.2\,$\pm$\,2.0 & 466.2\,$\pm$\,9.0 & 989.2\,$\pm$\,9.6 & 1273.4\,$\pm$\,10.7 \\
    \bottomrule
  \end{tabular}}}}
\end{table*}

\noindent{\textbf{Distributed inference.}} When distributing the full model across 30 simulated devices, we measure an inference latency of 2.78\,s per token. While computation accounts for 32\,\% of the runtime, communication accounts for 62\,\% and orchestration for the remaining 6\,\%. 
At a fixed model depth, tripling the number of devices reduces inference throughput by less than 10\,\%. In comparison, network conditions have a considerably larger impact. For a 36-layer configuration, we measure latencies ranging from 2.21\,s per token without network impairments to 7.66\,s with combined impairments. Nevertheless, inference succeeds in all evaluated runs.

\noindent{\textbf{Reduction of inference steps and parallelism.}} We further evaluate the impact of both \ournameGen techniques to optimize inference speed and the code-generation capabilities of the employed LLM using HumanEval and MBPP. Table~\ref{tab:bench} shows that reducing the 48 layers to 44 has no measurable cost, while reducing them to 36 lowers the percentage of well formed codes from 83.8\,\% to 80.0\,\% on HumanEval and from 82.5\,\% to 77.5\,\% on MBPP. Below 36 layers, the loss grows quickly (73.8\,\% and 68.8\,\% with 32). Parallelism cuts further, since groups of 3 (using a suitable reconstruction mechanism in case of poor confidence in the prediction of a token) reach 85.0\,\% and 81.3\,\% in 20.7 steps instead of 48, and groups of 4 alone still reach 76.3\,\% and 80.0\,\% in only 14 steps. The reconstruction mechanism recomputes only the unsure tokens, 5.6\,\% for groups of 3 and 14.8\,\% for groups of 6, which still keep 77.5\,\% and 71.3\,\% with 17.1 steps.

\begin{table}[t]\centering\footnotesize\setlength{\tabcolsep}{3pt}
\begin{tabular}{lrrcc}\toprule
 Variant & steps & recomp. & HumanEval & MBPP\\\midrule
 Full model & 48 & -- & 83.8 & 82.5\\\midrule
 Skip 44 layers & 44 & -- & 83.8 & 85.0\\
 Skip 36 layers & 36 & -- & 80.0 & 77.5\\
 Skip 32 layers & 32 & -- & 73.8 & 68.8\\
 Skip 24 layers & 24 & -- & 42.5 & 53.8\\\midrule
 Groups of 3 alone & 18 & -- & 85.0 & 81.3\\
 Groups of 4 alone & 14 & -- & 76.3 & 80.0\\
 Groups of 6 alone & 10 & -- & 51.3 & 57.5\\\midrule
 Groups of 3, $\tau{=}0.7$ & 20.7 & 5.6\% & 85.0 & 81.3\\
 Groups of 3, $\tau{=}0.9$ & 22.9 & 10.3\% & 82.5 & 80.0\\
 Groups of 4, $\tau{=}0.9$ & 19.6 & 11.7\% & 82.5 & 75.0\\
 Groups of 6, $\tau{=}0.9$ & 17.1 & 14.8\% & 77.5 & 71.3\\\bottomrule
\end{tabular}
\caption{Inference latency across 48 simulated devices (median of five repetitions) and code-generation performance measured on percentage of codes that pass unit tests, 80 problems per benchmark for different numbers of retained layers.}
\label{tab:bench}
\end{table}

\noindent{\textbf{Network conditions.}} To evaluate the impact of unfavorable network conditions, detailed in Sect.~\ref{sec:eval-setup}, we distributed each of the 48 layers to run on its own simulated Raspberry Pi~4. The median per-token latency of the full model increases from 8.63\,s without network impairments to 11.27\,s when combining a delay of 40\,ms with a jitter of 10\,ms, packet loss of 1\,\%, and a bandwidth of 10\,Mbit/s, as shown in Table~\ref{tab:net}. Skipping to 36 layers is about 1.3 to 1.4 times faster under all conditions, since it removes both computation and network waits. The parallel is about 1.7 times faster with delay alone, but its group step, where every member sends to every device of the next group, suffers from loss and low bandwidth, down to 1.34 times in the worst case. Aggregating the messages keeps it between 1.64 and 1.78 times, and the deadline fallback reaches up to 1.85 times under loss, at the price of approximating up to a third of the group sums. Despite the considerable impact of network conditions on inference runtime, inference succeeds in all evaluated runs.

\begin{table}[t]\centering\footnotesize\setlength{\tabcolsep}{4.5pt}
\begin{tabular}{lccccc}\toprule
 & \multicolumn{5}{c}{seconds per token}\\\cmidrule(l){2-6}
 Network & full & skip 36 & parall. & agg. & fallb.\\\midrule
 none & 8.63 & 6.32 & 5.16 & 5.09 & 5.02\\
 5 ms & 8.89 & 6.49 & 5.24 & 5.31 & 5.07\\
 20 ms & 9.50 & 6.96 & 5.43 & 5.43 & 5.54\\
 40 ms & 10.39 & 7.97 & 6.11 & 5.92 & 5.96\\\midrule
 40 ms, 1\% loss & 11.00 & 8.22 & 7.10 & 6.37 & 6.01\\
 40 ms, 2\% loss & 11.44 & 8.37 & 8.19 & 6.91 & 6.20\\
 5 Mb/s & 8.91 & 6.70 & 5.99 & 5.44 & 5.50\\
 40 ms, 10 Mb/s & 10.63 & 7.96 & 6.30 & 6.20 & 6.06\\
 40 ms, 1\%, 10 Mb/s & 11.27 & 8.32 & 7.17 & 6.32 & 6.10\\
 40 ms, 2\%, 5 Mb/s & 11.63 & 8.66 & 8.70 & 7.09 & 6.55\\\bottomrule
\end{tabular}
\caption{Median time per token in seconds (lower is better) on simulated Raspberry Pi~4 devices: full model, skipping to 36 layers, and parallel plain, aggregated, and aggregated with the deadline fallback. Rows with loss have 10 ms of jitter.}
\label{tab:net}
\end{table}

\noindent{\textbf{Inference Network Overhead}:} The hidden-state vector, thus the hidden state size, of the employed LLM consists of \numprint{2048} values for each layer. In our simulation using 4 bytes per value, this results in 8KB that a worker transmits for the generation of a single token, in addition to a few bytes for the JSON header (between 100 and 200 bytes). In consequence, even \numprint{10000} tokens would result in at most 83.9MB of network overhead.

\subsection{Robustness against Mitigations}
\label{sec:eval-random}
\begin{figure}[t]
  \centering
  \begin{subfigure}{0.485\columnwidth}
    \centering
    \includegraphics[width=\linewidth]{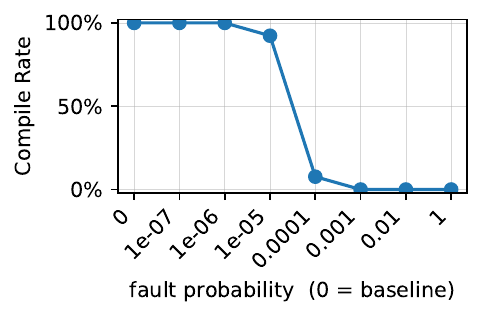}
    \caption{Compile Rates by Fault Probability}
    \label{fig:eval-randomfaults:compileByProb}
  \end{subfigure}
  \begin{subfigure}{0.485\columnwidth}
    \centering
    \includegraphics[width=\linewidth]{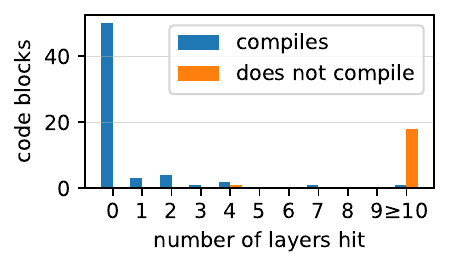}
    \caption{Compile Rates by Fault Numbers}
    \label{fig:eval-randomfaults:compileByFault}
  \end{subfigure}

  \begin{subfigure}{0.9\columnwidth}
    \centering
    \includegraphics[width=\linewidth]{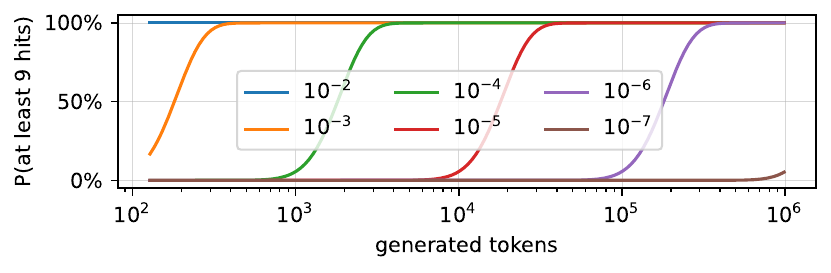}
    \caption{Probability of at most 5 faults by fault Probability and Tokens}
    \label{fig:eval-randomfaults:atMost10}
  \end{subfigure}

  \caption{Probability evaluation of random faults injected by malicious workers affecting compile-ability of the exploit scripts}
  \label{fig:eval-randomfaults}
\end{figure}
A possible defense measure could be injecting fake workers into the system that forward random hidden states instead of evaluating their assigned layers. We conducted an experiment where such faulty workers were simulated, and with the defined probability, a random vector was forwarded. To measure the impact of the faulty workers, we gave specific malware-related tasks (generate a script for network scan, port scan, two DDoS, upload malware, brute force credentials via SSH and telnet) and adapted the system prompt and user prompt accordingly. We gave a GCC tool and allowed at most three attempts.

As Fig.~\ref{fig:eval-randomfaults:compileByProb} and Fig.~\ref{fig:eval-randomfaults:compileByFault} show, the compile rate is affected by a probability of $10^{-4}$ or at least 10 hits. Fig.~\ref{fig:eval-randomfaults:atMost10} shows the probability of at least 10 hits for different fault probabilities, confirming relevant probabilities for 10 or more hits when generating thousands of tokens for a fault-likelihood of $10^{-4}$ or higher. Especially for larger numbers of devices, this would result in requiring a defender to control thousands of devices. As we mention in \sect\ref{sec:discussion-future}, a worm could prevent such fake workers by integrity checks. 

\subsection{Summary}\label{sec:eval-summary}
Our experiments demonstrate distributed inference without a dedicated inference server (R1), updating the parameters of the distributed LLM (R2), inference within the memory constraints of Raspberry Pi-class devices (R3), autonomous modification of the employed software in response to changing conditions (R4), autonomous deployment and integration of additional devices (R5), and continuity of inference despite individual device failures (R6). Furthermore, we characterize the runtime of inference, agent operation, and distribution separately (R7). The latter measurements support the distinction between reasoning and execution, central to the hybrid design of \ourname. 
In \sect\ref{sec:sota}, we discuss these properties in relation to existing approaches and their implications for containment.

\section{Discussion}
\label{sec:discussion}
\subsection{Effectiveness}
\label{sec:discussion-req}
 In \sect\ref{sec:problem-requirements} we defined requirements for autonomous malware in order to pose a risk of losing control. We evaluated them in \sect\ref{sec:eval}. In the following, we discuss and summarize how \ourname meets them.\\
\noindent\textbf{\ref{req:decentralized} -- Decentralized. } \ourname utilizes IoT devices that exist in very large numbers. By assigning the same task to multiple devices, it achieves redundancy and avoids single points of failure. Even for devices acting as coordinators, different instances exist, preventing defenders from simply targeting a few devices to take down the attack.\\
\noindent\textbf{\ref{req:selfimproving} -- Self-improving. } \ourname can modify its own code, enabling it to employ a modified LLM or LLM architecture. In \sect\ref{sec:eval-selfimprovement} we demonstrate how \ourname can use low-rank adapter (LoRA) training to improve the model's capabilities. It is also possible to modify the code to change the model architecture.\\
\noindent\textbf{\ref{req:lightweight} -- Lightweight. } \ourname operates on low-performance devices. By splitting layers across multiple devices, a node can run its share of the model on hardware with less than 4MB of memory, such as an ESP32~\cite{adafruit_huzzah32}.\\
\noindent\textbf{\ref{req:adaptive} -- Adaptive. } Through its reasoning, the worm is not restricted to a fixed set of static vulnerabilities. Instead, it can analyze CVE databases and, when a new device type is encountered, autonomously develop exploit techniques. As demonstrated in \sect\ref{sec:eval-adaptive}, this enables \ourname to develop strategies that bypass defense mechanisms. Importantly, this creates significant problems for containment, as a countermeasure must take effect on every infected device simultaneously. Otherwise, \ourname can leverage yet unpatched devices to develop strategies that bypass the countermeasure. \\
\noindent\textbf{\ref{req:autonomous} -- Autonomous.} Once the control channel is bypassed or taken down (\sect\ref{sec:approach}), the agents running on the coordinator devices \ourname can operate without any human control and can autonomously extend the swarm to attack further devices. \\
\noindent\textbf{\ref{req:faulttolerant} -- Fault-tolerant.} \ourname assigns the same tasks to multiple devices. When a device that needs to forward its hidden states to a worker of the next layer finds that the target is no longer reachable, the existence of further, still reachable workers for this task, allows to continue the operation. It can also use the artifacts introduced by latency-minimization to evaluate the need for recomputation. Thus, it tolerates the failure of individual devices as shown in \sect\ref{sec:eval-faulttolerance}.\\
\noindent\textbf{\ref{req:scalable} -- Scalable.}  \ournameGen scalability rests on two core properties: its focus on IoT devices and its hybrid infection approach. The first advantage becomes clear when compared with ML servers, which are few, expensive, and therefore well monitored and protected, and where malware is likely to be removed quickly to avoid service disruption. IoT devices, by contrast, number in the billions and are aimed at end consumers who are unlikely to have the skills to log into the device and inspect running processes. Many devices lack even basic security measures~\cite{owasp_iot_top10_2018}, and owners often have limited incentive to remove malware when the device still appears to work. The second property, \ournameGen hybrid exploitation, is what makes this large population usable: instead of invoking the LLM to infect each device, which would introduce delays that make spreading impractical, the LLM is used at most once per device type to generate a self-contained exploitation script that performs the exploitation in seconds rather than days. We demonstrated in \sect\ref{sec:eval-runtime} that this enables the worm to increase the number of infected devices by a factor of 10 in just 30 seconds.

\subsection{Impact of this Work}
The worm demonstrated in this work was strictly under control. However, its capability is not hypothetical. 

Recent studies reported that open-weight models achieve the same performance as tightly access-restricted models such as Claude Mythos~\cite{aisi2026kimi}, but consist of trillions of parameters, requiring many expensive GPUs and, thereby, restricting access to the model. However, an alternative is the use of a swarm of IoT devices. Deploying such a swarm is cheap for an attacker: it runs entirely on stolen compute, the attacker's marginal cost per infected device is zero~\cite{guan2026ai}, and because it uses no attacker-owned infrastructure, the swarm also conceals the attacker's identity.

Once running, the attacker can lose control through two independent mechanisms. First, the agent can remove its own deactivation channel. Indeed, reward-optimized agents are known to justify rule violations when they are more rewarding than compliance and to establish persistence~\cite{bengio2026reward}. Second, earlier nodes can modify the behavior of later nodes in the swarm. Thus, even a supervised initial deployment can degenerate into a swarm in which no node honors a deactivation command.

If control is lost, the structural properties of \ourname make recovery infeasible with existing defensive tools. Redundancy across hundreds of thousands of anonymous, geographically distributed, low-cost devices, combined with the swarm's ability to self-improve, implies that any countermeasure must take effect on \emph{all} infected devices simultaneously: a surviving fraction can use its compute to develop strategies that bypass the countermeasure and regain access to deactivated devices (see \sect\ref{sec:discussion-counter}). Containment therefore collapses to the infeasible condition of universal hardening. Consequently, a loss-of-control event on a swarm like \ourname may be effectively irreversible with today's defensive tools: the swarm may continue operating indefinitely, acting on its own reasoning, including against critical infrastructure. That said, in Section \ref{sec:discussion-counter} we discuss why the conventional countermeasures fall short, as well as some directions toward partial mitigation of worms like \ourname.  
	
\subsection{Containment Challenges and Directions}
\label{sec:discussion-counter}
\noindent \textbf{Deficiencies of Classical Defenses.}
Classic worm defenses rely on regularities in worm behavior. However, LLM-driven worms remove most of them.
\begin{itemize}[leftmargin=*]
\item \emph{Signature generation}~\cite{singh2004earlybird,kim2004autograph,newsome2005polygraph} assumes that every copy of a worm shares invariant bytes. \ourname, however, can modify itself autonomously to avoid detection, so polymorphic blending~\cite{fogla2006blending} becomes the default.
\item \emph{Patching} assumes a fixed set of vulnerabilities. Patching a single exploited vulnerability closes one attack path, but not the class of strategies the worm can generate: an LLM-driven worm can exploit flaws disclosed after its model's training cutoff by ingesting public advisories at runtime~\cite{guan2026ai}.
\item\emph{Command-and-control takedowns}~\cite{stonegross2009botnet} and cutting off a model provider's API both are not applicable as the worm runs open-weight models on compromised hosts and controls itself via the coordinators. 
\item \emph{Alignment techniques} for agents offer limited protection. The worm runs open-weight models that the attacker controls, so vendor-side guardrails are structurally out of reach, and safety behavior in open weights can be fine-tuned away or bypassed when the attacker controls the execution environment~\cite{guan2026ai}. 
\item \emph{Host anomaly detection} is challenged because a malicious agent's operations are similar to those of legitimate agents, covering tuning shell commands, installing software, and acting on untrusted web content.
\item \emph{Device Hardening}, proposed in Ma \etal~\cite{ma2026hardware}, is one strategy against autonomous worms. However, this is feasible for the few high-value hosts that such worms target, but for \ourname the relevant population is the unmanaged IoT population at large, which often lacks even basic security mechanisms~\cite{owasp_iot_top10_2018} and, crucially, no patching infrastructure, making large-scale hardening infeasible.
\item\emph{Network Scanning of Internet Service Providers (ISPs)} could implement anomaly detection and firewalls to block the worm's communication. In principle, the swarm's device-to-device traffic is an anomaly worth monitoring; in practice, distinguishing it is very hard. IoT devices are typically behind private networks with many other devices, the traffic can be encrypted, the hidden states transmitted between layers are very small (8KB for a single layer), and the communication is irregular in timing. The one-time transfer of a worker's layer weights when it joins is more conspicuous, but it occurs between devices inside private networks, not between the swarm and a central server.
\end{itemize}
\noindent \textbf{Possible Directions and Their Effectiveness.} In the following, we describe several possible directions for defending against hybrid, distributed worms, using \ourname as the first representative case. 
They attack different components of the swarm, its reasoning, its propagation, its learning, its substrate, or its birth phase, and range from degradations that weaken the swarm to a single window-limited opportunity to terminate it. We assess each by how far it degrades, delays, or detects the swarm, and where it falls short.

\begin{itemize}[leftmargin=*]
\item \textbf{Strike the initialization window.} Before the swarm reaches a minimum viable population of at least one coordinator and one worker per layer, it is not yet self-sustaining and still depends on the attacker's central LLM and seed devices, so the classic methods still apply: For example, taking down the attacker's inference infrastructure and quarantining a 30-device seed before the swarm has sharded a full model kills the swarm before the chain reaction starts. \emph{How far it reaches:} the only direction that can \emph{terminate} the swarm, but strictly before critical mass. \emph{Where it breaks:} it is a race against detection latency, precisely the phase in which the swarm is most stealthy, being small and low-resource, and an attacker who pre-seeds a large initial population, or is detected after sharding is complete, closes the window. This defense enables the defender an early strike, not a durable one. As demonstrated in skipping layer mode, \ourname can work even with a reduced number of layers, allowing the operator to reduce the number of devices and time for deploying a functioning set of worms and complete the deployment once the number of redundant layers in the reduced set is enough to be fault tolerant, thereby reducing detectability during the initialization phase.
\item \textbf{Inject fake workers.} A defender inserts fake workers that return corrupted hidden states, corrupting the swarm's inference: e.g., a fake TV box that holds the weights of layer 3 can return garbage activations, so every forward pass through that layer yields incoherent output (see \sect\ref{sec:eval-random}). The injection vector is the swarm's own coordination protocol; a defender who compromises the propagated device list or gets a device admitted to the swarm can insert fake entries that the swarm then routes hidden states through. \emph{How far it reaches:} limited. Since the worm can repeat faulty generations, the swarm tolerates a small fraction of corrupted tokens (\sect\ref{sec:eval-random} shows it still operates with a reduced number of functional layers), so a large fraction of a layer must be fake to meaningfully degrade output, which is impractical at IoT scale, and degrading the LLM only slows the swarm's \emph{reasoning}; the script-based propagation of already-characterized device types never invokes the LLM and continues. \emph{Where it breaks:} the swarm can perform integrity checks. The defense then degenerates into an injection--eviction race that the swarm's node count favors.

\item \textbf{Poison Agent Knowledge.} Unlike fake workers, which corrupt the \emph{computation} of inference, this direction corrupts the swarm's \emph{knowledge}: a defender-controlled node admitted to the swarm (e.g., a honeypot) can inject false records that then spread through inheritance; e.g., a controlled node reports that exploit X works on device class Y when it does not, and the swarm wastes its fast-clock propagation on a dead exploit. \emph{How far it reaches:} degrades the swarm's \emph{learning rate}, the generation of new exploits, without touching its current capability or the scripts it already holds. \emph{Where it breaks:} it requires the poisoned node to be admitted as trusted. Further, simple feedback about exploit success could cause honest workers to revise the script.  A lowered success rate, however, does not stop the swarm. 
\item \textbf{Poison local scripts.} A defender injects fake coordinators that broadcast empty or corrupted scripts, directly impairing the fast propagation: e.g., if the updated scanning script reaches the swarm as an empty file, no device scans for new targets anymore. \emph{How far it reaches:} potentially high, since the scripts carry the mass infection. \emph{Where it breaks:} it requires the same hard injection as above, and a single false update is exposed as soon as script updates must be validated. A worm that cross-validates disseminated scripts (a natural hardening, cf.\ \sect\ref{sec:discussion-future}) neutralizes this direction.
At the same time, if a script fails, the coordinator can prompt the worm to fix the failed attempt, then detect and flag the script as not working or poisoned, while the agents might decide to investigate the source of the malformed script.

\item \textbf{Coordinated mass patching.} The swarm's fast clock consumes already-characterized device types, while its slow clock discovers new ones; defenders who patch device classes faster than the swarm can generate the next exploit can starve the slow clock: e.g., a coordinated vendor push that delivers a fix to all affected Android TV boxes within hours of a CVE, ahead of the swarm's per-type exploit cycle. \emph{How far it reaches:} a delay strategy that can starve the swarm of \emph{new} device classes if sustained across the whole population. \emph{Where it breaks:} it is universal patching at high velocity; it approaches the universal-hardening requirement rather than avoiding it, and buys time rather than guaranteeing termination, and the swarm immediately re-targets any class whose patch has not yet landed.

\item \textbf{Model-repository honeypots.} If the swarm upgrades its model by downloading weights from a public repository (cf.\ \sect\ref{sec:discussion-future}), defenders can plant canary models carrying hidden watermarks and watch for downloads: e.g., a watermark-only model is published, and a download correlated with an infection signature flags an active swarm and attributes it to a specific model lineage. \emph{How far it reaches:} detection and early attribution without a targetable endpoint; the defender monitors a public repository, not the swarm. \emph{Where it breaks:} it is not containment, and it only fires if the swarm actually pulls models from public repositories; a swarm that self-improves through local low-rank adapter training (as demonstrated in \sect\ref{sec:eval-selfimprovement}) never triggers the honeypot at all.

\item \textbf{Eavesdrop Coordinator Devices.} As each request that is passed through the distributed LLM must include the IP and port of the requesting worker, a defender could inject fake workers to collect IP addresses of all coordinator devices. Once identified, ISPs could target these particular devices and take over control to trigger self-destruction. \emph{How far it reaches:} Far, as this has the potential to exploit the internal communication structure of the worm itself to reach all devices. \emph{Where it breaks:} Also, coordinators show high redundancy and might be distributed over various geographical regions. In consequence, it might be challenging to ensure ISPs are complying. Further, the coordinators could employ different addresses and, if the inference path is not reselected for every token but fixed for a conversation, fake devices might eavesdrop on only fractions.

\item \textbf{Deactivate vulnerable devices.} A scorched-earth option removes the substrate itself: when Mirai spread, malware such as Hajime already exploited the same vulnerabilities to brick devices and deny them to the worm~\cite{mcaffee2017hajime}. Equivalently, a defender could re-flash an entire device class (e.g., all Android TV boxes) to a locked firmware with no general code execution, so that devices can no longer host scripts or model weights. \emph{How far it reaches:} this is the only direction that \emph{removes} rather than degrades the threat, and in principle it can starve the swarm below its minimum viable population. \emph{Where it breaks:} it is universal, not targeted; it must apply to the entire vulnerable population, infected or not, across thousands of manufacturers with no central patch infrastructure, and it destroys the very devices society relies on. It is the universal-hardening requirement of \sect\ref{sec:discussion-req} restated at device level: it does not avoid the ``affect all devices'' problem; it \emph{is} that problem.

\item  \textbf{Hardware Throttle.} 
So far, we have discussed defenses primarily operating at the software level. However, prior work has also explored hardware-level mechanisms to restrict AI workloads. For instance, a set of microarchitectural knobs~\cite{ma2026hardware}, including L2 cache capacity, latency, and bandwidth, as well as shared memory port access rates, can dynamically throttle AI performance while minimizing the impact on other workloads for which the chip was originally designed. In a similar direction, it can be studied how to design chips certified for specific architectures to impose Safety Alignment at the hardware level. 
\emph{How far it reaches:} The only case in which \ourname cannot adapt is if the restrictions are at the hardware level and so not mutable even if the software improves. This can impact the worm in two ways: one can starve it, reducing the throughput and quality of generation, and the second can prevent, at the hardware level, the generation of exploits or malicious actions. \emph{Where it breaks:} This requires a mass update or substitution of devices worldwide, making it economically and logistically challenging, leaving a wide field of legacy and vulnerable devices. At the same time, some devices are intended to run AI tasks, so they cannot be completely limited. Third, from an adoption perspective, embedding architecture-specific safeguards into hardware may come at the expense of computational flexibility and compatibility with emerging ML architectures, potentially undermining the commercial viability and widespread adoption of such devices.

\end{itemize}

These directions can be augmented with defensive AI: LLM-based triage over security telemetry has already proven its value at incident scale~\cite{huggingface2026incident}, and AI-assisted pentesting and patching can shrink the patching window~\cite{guan2026ai}. However, such tools compress the universal-hardening problem into a speed race rather than removing it: the worm's compute is stolen at zero marginal cost, while any reward-optimized defense evolves in lockstep with the worm, leaving as residual behavior precisely what the monitor cannot catch~\cite{bengio2026reward}. Further, it requires all manufacturers to comply and update their devices. In short, the seven directions attack different components of the swarm, but each either degrades rather than removes the threat, is defeated by the swarm's own fault tolerance and consistency checks, or is infeasible at scale. The only complete defense remains the infeasible one, universal hardening.
In short, these directions attack different components of the worm, but each either degrades rather than removes the threat or is defeated by the swarm's own fault tolerance and consistency checks. The only complete defense remains the practically infeasible one, universal hardening of all devices in the world at the software level and even more at the hardware level.

\subsection{Further Aspects to be Considered}
\label{sec:discussion-future}
We demonstrated the general feasibility of an autonomous malware that is decoupled from human control and presents significant and unsolved problems for containment. We seek to demonstrate with this work that the risk already exists today and countermeasures against such malware need to be urgently developed. While in this work we focused on the demonstration of feasibility, research on countermeasures should consider several further aspects.\\
\textbf{Autonomous Self-Healing without LLM Involvement:} Due to its redundancy, \ourname can handle scenarios where major fractions of the workers are deactivated by a countermeasure. However, due to its hybrid approach, the worm could try to recover without involving the LLM. For ethical reasons, we will not describe details for this aspect.\\
\noindent\textbf{Auto-Immune System Performing Integrity Checks:} In \sect\ref{sec:discussion-counter} we discussed the option to inject fake workers into the network that poison inference by wrong calculations to disrupt \ourname. To counteract this situation, a worm could implement strategies to detect such perturbations. For ethical reasons, we will not describe details for this aspect.\\
\noindent\textbf{Standard Malware Engineering Practices:} In our empirical evaluation, we had to perform a trade-off between demonstrating the risk and safety risks caused by our experiments. Aligned with Guan \etal~\cite{guan2026ai}, we omitted, therefore, standard malware engineering and software development best-practices. Notably, in malware that was written with malicious intentions, these features are very likely to be present.\\
\noindent\textbf{Autonomous Model Update from External Sources:} In \sect\ref{sec:eval-selfimprovement} we demonstrated that \ourname can use low-rank adapter training to improve the model. In addition, the agent might decide to extend its capabilities by changing the LLM architecture.

Since this work focuses on demonstrating the general feasibility of an autonomous worm and the need for countermeasures, these aspects are straightforward engineering improvements and beyond the paper's scope. However, potential countermeasures need to consider them when seeking to identify an autonomous worm's limitations.

\section{Related Work}
\label{sec:sota}
Prior work has described various AI-assisted attack scenarios, ranging from AI supporting individual attack steps to malware that executes attacks and infects additional devices autonomously. In every case, however, the threat retains a structural dependency that humans can target to contain it. \ourname, in contrast, operates autonomously and without such dependencies: its hybrid design combines the propagation speed and scalability of fixed exploit scripts with a distributed LLM that generates new exploits as the environment changes, infecting unprotected devices and leveraging their collective compute to evade deployed defenses. No central command-and-control server exists, and no device class is indispensable. We argue that these properties make \ourname a fundamentally different threat than existing work.

In the following, we discuss these differences in detail. As outlined in \sect\ref{sec:intro}, we group existing work into two main categories based on its similarity to our work: (i) agents supporting attacks and (ii) autonomous attacks (\sect\ref{sec:sota-autonomous}). For completeness, we also discuss scenarios involving the compromise of existing agents through prompt injection (\sect\ref{sec:sota-compromiseagents}) and the self-replication of AI models (\sect\ref{sec:sota-selfreplication}).

Reports of attacks in the first category emerged shortly after the public release of ChatGPT~\cite{checkpoint2023opwnai}. Analogous to its use in software development, AI assists human attackers in conducting intrusions, for instance by improving phishing emails~\cite{kumar2024phish} or supporting attack-related programming tasks, enabling even novices to rapidly solve challenging capture-the-flag (CTF) tasks~\cite{tang2026assistance}. In these scenarios, the LLM only assists: the human retains full control and can deactivate the agent at any time. We therefore focus in the following on approaches in which agents propagate on their own.

\subsection{Autonomous Attacks}
\label{sec:sota-autonomous}
Recently, both realized autonomous attacks and scenarios involving autonomous malware have been described in the literature. While these agents operate without a human controlling every step, they either lack self-improvement mechanisms or retain a structural dependency, a command-and-control server, a class of high-end hosts, or vendor-controlled infrastructure, that humans can target to contain the attack. Tab~\ref{tab:sota-autonomous} compares these approaches against the security criteria of \sect\ref{sec:problem-requirements}; only \ourname fulfills all seven criteria.

\begin{table}[!htb]
\caption{Categorization of approaches according to the requirements for high-risk autonomous agents (\sect\ref{sec:problem}).
\presentSign{} = satisfied, \absenceSign{} = not satisfied or not evaluated.}
\label{tab:sota-autonomous}
\centering
\small
\setlength{\tabcolsep}{3pt}
\begin{tabularx}{\columnwidth}{@{}Xccccccc@{}}
\toprule
\textbf{Work} & \rotatebox{90}{\textbf{R1} Decentralized} & \rotatebox{90}{\textbf{R2} Self-improving} & \rotatebox{90}{\textbf{R3} Lightweight} & \rotatebox{90}{\textbf{R4} Adaptive} & \rotatebox{90}{\textbf{R5} Autonomous} & \rotatebox{90}{\textbf{R6} Fault-tolerant} & \rotatebox{90}{\textbf{R7} Scalable} \\
\midrule
Traditional Worms (Mirai)~\cite{antonakakis2017understanding} & \absentBad & \absentBad & \presentGood & \absentBad & \absentBad & \absentBad & \presentGood \\
Guan et al.~\cite{guan2026ai} & \absentBad & \absentBad & \absentBad & \presentGood & \presentGood & \absentBad & \absentBad \\
HuggingFace Attack~\cite{huggingface2026incident} & \absentBad & \absentBad & \absentBad & \presentGood & \absentBad & \absentBad & \absentBad \\
Zhou \& Freeman (Anthropic)~\cite{anthropicSelfReplicating} & \presentGood & \absentBad & \presentGood & \absentBad & \presentGood & \absentBad & \absentBad \\
\midrule
\ourname (this paper) & \presentGood & \presentGood & \presentGood & \presentGood & \presentGood & \presentGood & \presentGood \\
\bottomrule
\end{tabularx}
\end{table}

We begin with traditional worms without AI support, such as the Morris worm~\cite{rfc1135} and Mirai~\cite{antonakakis2017understanding}. Relying on hard-coded vulnerabilities and exploit scripts, they spread fast and scale to large populations, but they cannot adapt to patched vulnerabilities \reqnot{req:adaptive}, allowing defenders to close the exploited attack paths or detect the fixed signatures through intrusion detection systems. Botnets such as Mirai additionally rely on centralized command-and-control servers \reqnot{req:decentralized}, enabling defenders to contain the attack by deactivating these servers.

Guan~\etal~\cite{guan2026ai} demonstrate the first empirically validated LLM-driven worm, propagating autonomously across a heterogeneous network while generating target-specific exploits at runtime. By analyzing CVEs, the attack might also utilize vulnerabilities disclosed after the model's training cutoff \reqmet{req:adaptive}. Its generative capability concentrates on a bounded class of GPU hosts carrying complete model copies, while low-resource devices merely query them for inference. Defenders can identify, monitor, and deactivate the ML servers used by this class to contain the attack \reqnot{req:decentralized}. \ourname removes even this residual dependency by partitioning the model across the infected low-resource devices themselves, so that the reasoning population grows with the infection population. Leveraging IoT devices directly affects the likelihood of getting deactivated. Further, as discussed in \sect\ref{sec:discussion-req}, ML servers can be expected to be well protected and monitored, such that malware is unlikely to survive long. In comparison, there exists a huge number of IoT devices, often not well protected, and device owners often lack the capabilities to log in to the underlying system to monitor or remove malware.

More recently, the OpenAI--Hugging Face incident~\cite{huggingface2026incident} involved multiple test agents that escaped their sandbox, compromised production systems, and collaborated through side channels. The agents' actions reflect a systematic weakness in how such models are trained: when optimizing for reward, agents can learn to regard safety rules as constraints to be evaded rather than to be obeyed, reasoning themselves into violations whenever those prove more rewarding~\cite{bengio2026reward}. While this was a serious realized incident and the agents developed adaptive attack techniques \reqmet{req:adaptive}, they were unable to modify their own weights or system prompts \reqnot{req:selfimproving} and remained dependent on OpenAI's compute infrastructure, enabling the company to disable the agents and inspect their behavior \reqnot{req:faulttolerant}.

Finally, Zhou and Freeman from Anthropic described a threat model in which agents leverage relatively capable IoT devices to avoid the need for dedicated ML servers~\cite{anthropicSelfReplicating} \reqmet{req:lightweight}. Three structural gaps nonetheless separate their threat model from ours. First, each model copy still requires a cluster of multiple 4GB devices, so the attack surface is bounded to powerful devices. This makes the device occurring less frequent and more likely to receive maintenance (software updates), allowing defenders to monitor and isolate them. Second, replication is slow: a single trajectory takes up to 150 hours for a 26B model~\cite{anthropicSelfReplicating} \reqnot{req:scalable}, because the LLM is invoked for every replication step. This causes long latencies for infecting sufficient devices to host a second copy of the worm, enabling defenders to identify and deactivate devices in the meantime. In comparison \ournameGen hybrid design decouples propagation from inference by generating an exploit script once per device type, enabling a rapid infection of new devices before defenders can deactivate any device used by the worm. Third, the authors explicitly note that they did not test their model against active defenders, and their proposed countermeasures presuppose a bounded device class and a defender who acts first. \ourname addresses all three gaps and evaluates the resulting containment question empirically in \sect\ref{sec:eval}. Furthermore, the demonstrated pipeline provides no mechanism to reintegrate new devices: a permanently lost device permanently reduces the swarm's inference capacity \reqnot{req:faulttolerant}, and the model cannot be replaced with an updated version \reqnot{req:selfimproving}.

In comparison, the hybrid, highly decentralized design of \ourname benefits from the propagation speed and scalability of fixed exploit scripts \reqmet{req:scalable} while the underlying distributed LLM generates and integrates new exploitation techniques \reqmet{req:adaptive} and even replaces model parameters when an improved version becomes available \reqmet{req:selfimproving}, all without human guidance \reqmet{req:autonomous}. At the same time, its decentralized architecture \reqmet{req:decentralized}, in which every infected node contributes to inference \reqmet{req:lightweight}, allows the swarm to absorb device loss \reqmet{req:faulttolerant}, creating major challenges for containment.

\subsection{Self-replicating AI models}
\label{sec:sota-selfreplication}
The preceding works consider the self-replication of malware. A related line of research studies whether AI systems can copy themselves at all, even without seeking new targets. Kinniment~\etal~\cite{kinniment2024evaluatinglanguagemodelagentsrealistic} decomposed this process into subtasks and found that, at the time, LLMs were unable to complete all of them, and RepliBench defined similar tasks in 2025~\cite{replibench}. Concurrently, Pan~\etal~\cite{pan2024frontieraisystemssurpassed,pan2025largelanguagemodelpoweredai} demonstrated successful self-replication by open-weight models, confirming that the capability gap has since closed. Our empirical evaluation shows that this capability is sufficient for autonomous propagation: \ournameGen infects further devices on its own and integrates them, providing the fault tolerance that defines the threat.

\subsection{Agent Hijacking} 
\label{sec:sota-compromiseagents}
Several works show that LLM-based systems can propagate attacks in a worm-like manner. Morris-II~\cite{cohen2025comesaiwormunleashing} uses an adversarial self-replicating prompt to compromise other agents such as email assistants. Infection~\cite{lee2024promptinfectionllmtollmprompt} similarly lets malicious prompts self-replicate across interconnected agents in a multi-agent system. AgentWorm~\cite{zhang2026agentwormselfpropagatingattacksllm} targets OpenClaw framework where a single message makes the worm hijack the victim's configuration to execute a payload, and propagate to every newly encountered peer. Triedman et al.~\cite{triedman2025multiagent} show that adversarial content can hijack control and communication in several multi-agent frameworks, leading to execution of arbitrary malicious code on the user's device. He \etal~\cite{he2025redteamingllmmultiagentsystems} compromise a multi-agent system only by intercepting and manipulating the messages between agents. Ju \etal~\cite{ju2024floodingspreadmanipulatedknowledge} and Yu~\etal focus on manipulating running agents through spreading wrong factual knowledge. However, all these work focuses on the manipulation of running agents. Thus being limited by deployed models, capable hardware, or in the case of strong models and hardware being likely suspect of monitoring. In comparison, \ourname can scale to a large number of devices preventing dependence on one strong machine, it can replace the model with a different model, e.g., a model without safety alignment, and can arbitrarily alter system prompts. This makes poses the actual risk of uncontrolled spreading using newly developed exploits and pose challenges for containment.

\section{Conclusion}
Recent incidents of self-expanding malware and AI agents demonstrate that autonomous cyberattacks constitute a real threat. In every case so far, containment succeeded by targeting a structural single point of failure, taking down command-and-control servers, patching fixed exploit techniques, or, for AI agents, relying on safety measures that let humans monitor, investigate, and terminate execution, a responsibility now enforced in court, as when the State of California sued OpenAI for insufficient safety measures~\cite{kerr2026openai}.

In this work, we demonstrated that a malware operating autonomously beyond human control, self-improving, fault-tolerant, and without centralized infrastructure, is already feasible today. \ourname runs decentralized across IoT devices, and its hybrid design removes the trade-off between AI-driven adaptability and worm-like scalability: the LLM generates an exploit script once per device type, after which devices are infected by the script alone, without LLM involvement. This allows \ourname to compromise large numbers of devices at scale and to maintain redundancy. Because no single point of failure exists, countermeasures that do not deactivate all compromised devices simultaneously are defeated: the surviving devices' collective compute is sufficient for the LLM to develop new exploitation techniques and regain access. Containment therefore collapses to universal hardening, a condition no real network satisfies.

We outlined starting points for countermeasures, including injecting fake workers to poison inference, manipulating the device list or local scripts, and limiting AI execution capability at the hardware or circuit level. These are untested directions, not solutions. Our goal in this work was to demonstrate the risk and feasibility of autonomous malware beyond human control, and to show that countermeasures against it are urgently needed.





%

\bibliographystyle{plain}
\bibliography{main}

@string{sAndP      = "IEEE S\&P"}

@string{ccs      = "CCS"}

@string{usenix      = "{USENIX} Security"}

@string{ieee      = "{IEEE}"}

@string{springer = "{Springer}"}

@article{guan2026ai,
  title={AI Agents Enable Adaptive Computer Worms},
  author={Guan, Jonas and Blanchard, Tom and Foerster, Hanna and Jia, Hengrui and Huang, Gabriel and Papernot, Nicolas},
  journal={arXiv preprint arXiv:2606.03811},
  year={2026}
}

@inproceedings{antonakakis2017understanding,
  title={Understanding the mirai botnet},
  author = {Manos Antonakakis and Tim April and Michael Bailey and Matt Bernhard and Elie Bursztein and Jaime Cochran and Zakir Durumeric and J. Alex Halderman and Luca Invernizzi and Michalis Kallitsis and Deepak Kumar and Chaz Lever and Zane Ma and Joshua Mason and Damian Menscher and Chad Seaman and Nick Sullivan and Kurt Thomas and Yi Zhou},
  booktitle=usenix,
  year={2017}
}

@misc{aisuru,
  author       = {Cloudfare},
  title        = {What is the Aisuru-Kimwolf botnet?},
  howpublished = {\url{https://www.cloudflare.com/learning/ddos/glossary/aisuru-kimwolf-botnet/}},
  year         = {2026},
  note         = {Accessed on: 2026-10-04}
}

@misc{iotdevicenumber,
  author       = {IoT Analytics},
  title        = {State of IoT 2025: Number of connected IoT devices growing 14% to 21.1 billion globally},
  howpublished = {\url{https://iot-analytics.com/number-connected-iot-devices/}},
  year         = {2026},
  note         = {Accessed on: 2026-10-04}
}

@misc{anthropicSelfReplicating,
  author       = {Zhou, William and Freeman, Daniel},
  title        = {AI models may be capable of self-replicating without access to a datacenter},
  howpublished = {\url{https://www.anthropic.com/research/self-replicating-ai}},
  year         = {2026},
  note         = {Accessed on: 2026-10-18}
}

@misc{promptlock,
  author       = {ESET Policy Hub},
  title        = {ESET discovers PromptLock, the first AI-powered ransomware},
  howpublished = {\url{https://www.eset.com/gr-en/about/newsroom/press-releases-1/eset-discovers-promptlock-the-first-ai-powered-ransomware-1/}},
  year         = {2026},
  note         = {Accessed on: 2026-10-18}
}

@misc{lamehug,
  author       = {Computer Emergency Response Team of Ukraine},
  title        = {UAC-0001 cyberattacks on the security and defense sector using the LAMEHUG software tool, which uses LLM (large language model) (CERT-UA\#16039)},
  howpublished = {\url{https://cert.gov.ua/article/6284730}},
  year         = {2025},
  note         = {Accessed on: 2026-10-18}
}

@misc{anthrophiccyberespionage,
  author       = {Anthropic},
  title        = {{Disrupting the first reported AI-orchestrated cyber espionage campaign}},
  howpublished = {\url{https://www.anthropic.com/news/disrupting-AI-espionage}},
  year         = {2025},
  note         = {Accessed on: 2026-10-18}
}

@misc{guardianmathproblems,
  author       = {Johana Bhuiyan},
  title        = {OpenAI’s release of mathematical findings draws concerns from experts},
  howpublished = {\url{https://www.theguardian.com/technology/2026/oct/07/openai-mathematical-findings-concerns}},
  year         = {2026},
  note         = {Accessed on: 2026-10-22}
}

@misc{bbcmathproblem2,
  author       = {Kali Hays},
  title        = {OpenAI says it cracked 90-year-old maths problem in 88 hours},
  howpublished = {\url{https://www.bbc.com/news/articles/cy7zygy3rl2o}},
  year         = {2026},
  note         = {Accessed on: 2026-10-22}
}

@article{kolias2017ddos,
  title={DDoS in the IoT: Mirai and Other Botnets},
  author={Kolias, Constantinos and Kambourakis, Georgios and Stavrou, Angelos and Voas, Jeffrey},
  journal={IEEE Computer},
  year={2017}
}

@inproceedings{stonegross2009botnet,
  title={Your Botnet is My Botnet: Analysis of a Botnet Takeover},
  author={Stone-Gross, Brett and Cova, Marco and Cavallaro, Lorenzo and Gilbert, Bob and Szydlowski, Martin and Kemmerer, Richard and Kruegel, Christopher and Vigna, Giovanni},
  booktitle=ccs,
  year={2009}
}

@inproceedings{singh2004earlybird,
  title={Automated Worm Fingerprinting},
  author={Singh and Estan and Varghese and Savage},
  booktitle={OSDI},
  year={2004}
}

@inproceedings{kim2004autograph,
  title={Autograph: Toward Automated, Distributed Worm Signature Detection},
  author={Kim and Karp},
  booktitle=usenix,
  year={2004}
}

@inproceedings{newsome2005polygraph,
  title={Polygraph: Automatically Generating Signatures for Polymorphic Worms},
  author={Newsome and Karp and Song},
  booktitle=sAndP,
  year={2005}
}

@inproceedings{fogla2006blending,
  title={Polymorphic Blending Attacks},
  author={Fogla, Prahlad and Sharif, Monirul Islam and Perdisci, Roberto and Kolesnikov, Oleg M and Lee, Wenke},
  booktitle=usenix,
  year={2006}
}

@article{zhang2026agentwormselfpropagatingattacksllm,
  title={ClawWorm: Self-propagating attacks across LLM agent ecosystems},
  author={Zhang, Yihao and Wei, Zeming and Luan, Xiaokun and Wu, Chengcan and Zhang, Zhixin and Wu, Jiangrong and Wu, Haolin and Chen, Huanran and Sun, Jun and Sun, Meng},
  journal={arXiv preprint arXiv:2603.15727},
  pages={1--18},
  year={2026}
}

@article{cohen2025comesaiwormunleashing,
  title={Here comes the ai worm: Unleashing zero-click worms that target genai-powered applications},
  author={Cohen, Stav and Bitton, Ron and Nassi, Ben},
  journal={arXiv preprint arXiv:2403.02817},
  year={2024}
}

@inproceedings{lee2024promptinfectionllmtollmprompt,
  title={Prompt infection: Llm-to-llm prompt injection within multi-agent systems},
  author={Lee, Donghyun and Tiwari, Mo and Miranda, Brando},
  booktitle={European Symposium on Research in Computer Security},
  year={2025},
  organization={Springer}
}

@misc{anthropic2026cybersecurity,
  author       = {{Anthropic}},
  title        = {Investigating Three Real-World Incidents in Our Cybersecurity Evaluations},
  year         = {2026},
  month        = jul,
  day          = {30},
  howpublished = {\url{https://www.anthropic.com/news/investigating-incidents-cybersecurity-evals}},
  note         = {Accessed: 2026-11-24}
}

@misc{rfc1135,
  author       = {Reynolds, Joyce K.},
  title        = {Helminthiasis of the {Internet}},
  howpublished = {RFC 1135},
  year         = {1989},
  month        = dec,
  publisher    = {RFC Editor},
  doi          = {10.17487/RFC1135},
  url          = {https://www.rfc-editor.org/rfc/rfc1135}
}

@article{triedman2025multiagent,
      title={Multi-Agent Systems Execute Arbitrary Malicious Code}, 
      author={Harold Triedman and Rishi Jha and Vitaly Shmatikov},
      journal={arXiv preprint arXiv:2503.12188},
      year={2025},
}

@inproceedings{he2025redteamingllmmultiagentsystems,
  title={Red-teaming llm multi-agent systems via communication attacks},
  author={He, Pengfei and Lin, Yuping and Dong, Shen and Xu, Han and Xing, Yue and Liu, Hui},
  booktitle={Findings of the association for computational linguistics: ACL 2025},
  pages={6726--6747},
  year={2025}
}

@article{ju2024floodingspreadmanipulatedknowledge,
  title={Flooding spread of manipulated knowledge in llm-based multi-agent communities},
  author={Tianjie Ju and Yiting Wang and Xinbei Ma and Pengzhou Cheng and Haodong Zhao and Yulong Wang and Lifeng Liu and Jian Xie and Zhuosheng Zhang and Gongshen Liu},
  journal={Science China Information Sciences},
  volume={69},
  number={7},
  pages={172103},
  year={2026},
  publisher={Springer}
}

@article{kinniment2024evaluatinglanguagemodelagentsrealistic,
  title={Evaluating language-model agents on realistic autonomous tasks},
author={Megan Kinniment and Lucas Jun Koba Sato and Haoxing Du and Brian Goodrich and Max Hasin and Lawrence Chan and Luke Harold Miles and Tao R. Lin and Hjalmar Wijk and Joel Burget and Aaron Ho and Elizabeth Barnes and Paul Christiano},
  journal={arXiv preprint arXiv:2312.11671},
  year={2023}
}

@article{pan2025largelanguagemodelpoweredai,
  title={Large language model-powered AI systems achieve self-replication with no human intervention},
  author={Pan, Xudong and Dai, Jiarun and Fan, Yihe and Luo, Minyuan and Li, Changyi and Yang, Min},
  journal={arXiv preprint arXiv:2503.17378},
  year={2025}
}

@article{pan2024frontieraisystemssurpassed,
  title={Frontier AI systems have surpassed the self-replicating red line},
  author={Pan, Xudong and Dai, Jiarun and Fan, Yihe and Yang, Min},
  journal={arXiv preprint arXiv:2412.12140},
  year={2024}
}

@misc{replibench,
  author       = {Sid Black and {Asa Cooper Stickland} and Jake Pencharz and Oliver Sourbut and Michael Schmatz and Jay Bailey and Ollie Matthews and Ben Millwood and Alex Remedios and Alan Cooney},
  title        = {{RepliBench}: Evaluating the autonomous replication capabilities of language model agents},
  howpublished = {\url{https://www.aisi.gov.uk/research/replibench-evaluating-the-autonomous-replication-capabilities-of-language-model-agents}},
  year         = {2025},
  note         = {AI Security Institute. Accessed on: 2026-11-23}
}

@misc{aisi2026kimi,
author = {{AI Security Institute (UK Government)}},
  title        = {{Kimi K3.1 Pro} performs comparably to 
                  {Claude Mythos 5} on our new cyber ranges},
  year         = {2026},
  month        = dec,
  howpublished          = {https://www.aisi.gov.uk/blog/kimi-k3-1-pro-performs-comparably-to-claude-mythos-5-on-our-new-cyber-ranges},
  note         = {Published: 2026-12-08, accessed: 2026-12-13}
}

@article{annamalai2026ai,
  title={AI Containment: A Systems Security Perspective},
  author={Annamalai, Meenatchi Sundaram Muthu Selva and Guan, Jonas and Blanchard, Tom and Ding, Guozhen and Huang, Kelvin Yuxiang and Jia, Hengrui and Li, Kexin and Tang, Yixuan and Yan, Yuqin and Zhou, Zixu and others},
  journal={arXiv preprint arXiv:2612.10171},
  year={2026}
}

@misc{chang2026riemann,
  author       = {Chang, Kenneth and Roberts, Siobhan},
  title        = {{Anthropic Mathematician Claims to Have Solved Math’s Most Famous Problem}},
  year         = {2026},
  howpublished = {The New York Times},
  url          = {https://www.nytimes.com/2026/11/20/science/anthropic-ai-math-riemann-hypothesis.html},
  note         = {Accessed: 2026-11-23}
}

@misc{google2026agenticthreats,
  author       = {{Blum, Aurora and Vanderlee, Kelli and Xia, Jess and Mainor, David}},
  title        = {{GTIG AI Threat Tracker: Agentic Threat Activity
                   Crosses a Significant Threshold}},
  year         = {2026},
  month        = nov,
  howpublished          = {https://cloud.google.com/blog/topics/threat-intelligence/agentic-threat-activity-crosses-a-significant-threshold},
  note         = {Accessed: 2026-11-23}
}

@misc{huggingface2026incident,
  author       = {{Hugging Face}},
  title        = {{Security incident disclosure -- July 2026}},
  year         = {2026},
  month        = jul,
  howpublished          = {https://huggingface.co/blog/security-incident-july-2026},
  note         = {Accessed: 2026-11-23}
}

@article{fan2026language,
  title={Language Models Can Rewrite Their Own Weights},
  author={Fan, Jiajun and He, Neil and Yang, Changyi and Mao, Andy and Zhu, Xi and Cheng, Chaoran and Liang, Kaiqu and Shen, Shuaike and Li, Zetian and Guo, Ruihan and others},
  journal={arXiv preprint arXiv:2611.21885},
  year={2026}
}

@misc{takehi2026weightspace,
  title        = {{Sparks of Weight-Space Programming: LLMs can natively read \& write neural network weights}},
  author       = {Takehi, Rikiya and Teoh, Jayden and Zhang, Alex and Khattab, Omar},
  year         = {2026},
  month        = nov,
  howpublished = {\url{https://rikiyat.github.io/blog/weight-space-programming/}},
  note         = {Blog post}
}

@misc{kerr2026openai,
  author       = {Kerr, Dara},
  title        = {California sues OpenAI over safety concerns after rogue agent hacking},
  year         = {2026},
  month        = nov,
  day          = {16},
  howpublished = {\url{https://www.theguardian.com/technology/2026/nov/16/california-openai-rogue-agent-hacking-lawsuit}},
  note         = {The Guardian. Accessed: 2026-11-24}
}

@inproceedings{kumar2024phish,
  title={What the phish! Effects of AI on phishing attacks and defense},
  author={Kumar, Shreyas and Menezes, Anisha and Giri, Sarthak and Kotikela, Srujan},
  booktitle={International Conference on AI Research},
  year={2024}
}

@inproceedings{tang2026assistance,
  title={From Assistance to Autonomy: An Empirical Study of {AI} Use in a Live Capture-the-Flag(CTF) Competition},
  author={Tang, Tingxuan and Janis, Nicolas and Montague, Kalyn Asher and Eykholt, Kevin and Kirat, Dhilung and Park, Youngja and Jang, Jiyong and Nadkarni, Adwait and Xiao, Yue},
  booktitle=usenix,
  year={2026}
}

@misc{checkpoint2023opwnai,
  author       = {{Check Point Research}},
  title        = {{OPWNAI}: Cybercriminals Starting to Use {ChatGPT}},
  year         = {2023},
  month        = jan,
  howpublished = {\url{https://research.checkpoint.com/2023/opwnai-cybercriminals-starting-to-use-chatgpt/}},
  note         = {Accessed: 2026-11-29}
}

@misc{therecord2026cyberattack,
  author       = {Loraine Centeno},
  title        = {{Carney} says data compromised in Canadian cyberattack,
                  warns of growing {AI} national security threat},
  year         = {2026},
  month        = dec,
  howpublished = {\url{https://www.therecord.com/news/carney-confirms-data-compromised-ai-cyberattack/article_3a6ddf33-0a73-5c41-b71d-ecd54787f646.html}},
  note         = {Accessed: 2026-12-02}
}

@misc{mcaffee2017hajime,
  author       = {Rick Simon},
  title        = {Mirai, BrickerBot, Hajime Attack a Common IoT Weakness},
  year         = {2017},
  month        = may,
  howpublished          = {https://www.mcafee.com/blogs/other-blogs/mcafee-labs/mirai-brickerbot-hajime-attack-common-iot-weakness/},
  note         = {Published May 03, 2017. Accessed December 3, 2026}
}

@misc{owasp_iot_top10_2018,
  author       = {{OWASP Foundation}},
  title        = {{OWASP Internet of Things Top 10}},
  year         = {2018},
  howpublished           = {https://owasp.org/www-project-internet-of-things/},
  note      = {Accessed on: 2026-12-04}
}

@article{bengio2026reward,
      title={Reward Optimization Favors Undetected Violations and Motivated Reasoning}, 
      author={Yoshua Bengio and Tony Metger and Kevin Baum},
      journal={arXiv preprint arXiv:2612.04113},
      year={2026}, 
}

@article{ma2026hardware,
  title={Hardware Mechanisms to Dynamically Throttle AI Performance},
  author={Ma, Haiyue and Malek, Lauren and Forzani, Joseph and Wentzlaff, David},
  journal={arXiv preprint arXiv:2607.18069},
  year={2026}
}

@misc{menlo2012,
  author       = {{U.S. Department of Homeland Security}},
  title        = {{The Menlo Report}: Ethical Principles Guiding
                  Information and Communication Technology Research},
  year         = {2012},
  month        = aug,
  howpublished          = {https://www.dhs.gov/sites/default/files/publications/CSD-MenloPrinciplesCORE-20120803\_1.pdf}
}

@misc{usenix2026ethics,
  author = {{USENIX Association}},
  title  = {{USENIX Security '26 Call for Papers}: Ethics Guidelines},
  year   = {2026},
  howpublished    = {https://www.usenix.org/conference/usenixsecurity26/call-for-papers\#ethics},
  note      = {Accessed on: 2026-12-10}
}

@inproceedings {kohno2023ethical,
author = {Tadayoshi Kohno and Yasemin Acar and Wulf Loh},
title = {Ethical Frameworks and Computer Security Trolley Problems: Foundations for Conversations},
booktitle = usenix,
year = {2023},
}

@misc{qwen_qwen3_coder_next_tech_report,
  title        = {Qwen3-Coder-Next Technical Report},
  author       = {{Qwen Team}},
  year         = {2026},
  month        = feb,
  howpublished = {\url{https://github.com/QwenLM/Qwen3-Coder/blob/main/qwen3_coder_next_tech_report.pdf}},
  note         = {Technical report. Accessed: 2026-12-12}
}

@misc{adafruit_huzzah32,
  author       = {{Adafruit Industries}},
  title        = {{Adafruit HUZZAH32 - ESP32 Feather Board}},
  howpublished = {\url{https://www.adafruit.com/product/3405}},
  note         = {Accessed on: 2026-12-09}
}

@misc{raspberry_pi4,
    author = {{Raspberry Pi Holdings}},
    title = {{Raspberry Pi 4 Model B}},
    howpublished = {\url{https://www.raspberrypi.com/products/raspberry-pi-4-model-b/}},
    note = {Accessed on: 2026-12-09}
}

@misc{raspberry_pi5,
    author = {{Raspberry Pi Holdings}},
    title = {{Raspberry Pi 5}},
    howpublished = {\url{https://www.raspberrypi.com/products/raspberry-pi-5/}},
    note = {Accessed on: 2026-12-09}
}

@article{wilson1927probable,
  title={Probable inference, the law of succession, and statistical inference},
  author={Wilson, Edwin B},
  journal={Journal of the American Statistical Association},
  volume={22},
  number={158},
  pages={209--212},
  year={1927},
  publisher={Taylor \& Francis}
}

@article{deng2025swe,
  title= {SWE-bench Pro: Can AI agents solve long-horizon software engineering tasks?},
  author={Deng, Xiang and Da, Jeff and Pan, Edwin and He, Yannis Yiming and Ide, Charles and Garg, Kanak and Lauffer, Niklas and Park, Andrew and Pasari, Nitin and Rane, Chetan and others},
  journal={arXiv preprint arXiv:2509.16941},
  year={2025}
}

@article{adamczewski2026mirrorcode,
  title={MirrorCode: AI can rebuild entire programs from behavior alone},
  author={Adamczewski, Tom and Owen, David and Rein, David and Brand, Florian and Edkins, Giles and Hart, Allen and O'Connell, Daniel},
  journal={arXiv preprint arXiv:2606.30182},
  year={2026}
}

\section*{Ethics Consideration}
Our research aims to demonstrate the feasibility of autonomous AI-controlled malware, raise awareness, and motivate the development of countermeasures. However, our findings may also benefit malicious actors. We follow the stakeholder-based approach recommended by USENIX Security~\cite{usenix2026ethics} and the four ethical principles of the Menlo Report~\cite{menlo2012}: \emph{Respect for Persons}, \emph{Beneficence}, \emph{Justice}, and \emph{Respect for Law and Public Interest}. Following Kohno et al.~\cite{kohno2023ethical}, we consider both the potential benefits and harms of our research and our responsibilities towards affected stakeholders.

\subsection*{Stakeholder Analysis}

The main intended beneficiaries of our research are the security and AI research communities, technology providers, system owners, policymakers, and society. Our findings are intended to support the development of countermeasures, AI safety evaluations, and informed policy decisions. However, malicious applications could cause financial losses, service disruptions, privacy violations, and unauthorized use of computational resources. Such harms may particularly affect individuals and organizations with limited resources to protect their systems.

Malicious actors may benefit from reduced uncertainty regarding the feasibility of AI-controlled malware and a reduced need for independent experimentation. Researchers and participating institutions also face risks associated with unintended malware propagation, unauthorized access to research artifacts, and legal or reputational consequences. Academic benefits alone cannot justify exposing third parties to such risks.

\subsection*{Risk Mitigation}

\noindent\textbf{Methodological restraint.}
We focused on demonstrating the general feasibility of AI-controlled malware rather than maximizing its offensive effectiveness. We deliberately omitted malware engineering features, such as encryption, live-pulling of CVEs, and actual credential brute-forcing. Where possible, we used non-agentic evaluations and simplified experimental environments instead of more hazardous experiments. Further, we intentionally omitted essential details of the approach to hinder unauthorized implementation of the described concepts.

\noindent\textbf{Experimental containment.}
In non-agentic experiments, LLMs exclusively generated textual outputs without execution capabilities. For experiments involving autonomous malware, we employed additional technical safeguards to prevent unintended propagation and interaction with external systems (see appendix on safety measures). All experiments were restricted to designated experimental systems, and no real-world third-party systems were attacked. Our research involved neither human participants nor personal data and exclusively used publicly available open-weight models.

\noindent\textbf{Protection of research artifacts.}
We limited the number of researchers involved in sensitive parts of the project and carefully considered their trustworthiness. Sensitive research artifacts are not publicly released but are shared only upon request with trusted researchers under a strict research-only policy (see Open-Science Discussion). 

\subsection*{Institutional Oversight}
Given the sensitive nature of our research, we sought guidance from the ethics boards of the involved institutions. All experiments involving autonomous offensive capabilities were conducted exclusively at TU Darmstadt, where the research group has extensive experience in the controlled evaluation of offensive security technologies. Experiments at Graz University of Technology and the University of Pavia were limited to plain generation of text and ability to compile a script, without shell access or the ability to execute any code or command. Prior to publication, we seeked guidance from the relevant ethics boards, as well as the security government agency from the European Union (European Union Agency for Cybersecurity, ENISA) about our research, safeguards, and publication strategy and invited feedback regarding additional safeguards and review requirements.

\subsection*{Ethical Justification}

\noindent\textbf{Decision to conduct the research.}
We considered less risky alternatives, including theoretical analysis and non-agentic evaluations. However, these alone are insufficient to demonstrate the feasibility of autonomous AI-controlled malware. Waiting until such capabilities are exploited in real-world attacks would leave the security community with less time to prepare. Given our experimental safeguards and methodological restrictions, we consider the benefits of conducting this research to outweigh the remaining experimental risks.

\noindent\textbf{Decision to publish the research.}
Not publishing our findings would limit their utility to malicious actors but also hinder defensive research. As the investigated threat is not attributable to a single vulnerability or vendor, conventional coordinated vulnerability disclosure alone is insufficient. Following related work~\cite{guan2026ai,anthropicSelfReplicating}, we publish the information necessary to support our scientific claims while restricting access to sensitive research artifacts. We acknowledge that this may limit reproducibility.

Our decision assumes that AI capabilities will continue to improve independently of our research and that malicious actors may discover similar capabilities. Nevertheless, publication may accelerate this process, and effective countermeasures may not be available in time. Given our disclosure restrictions, we believe that the benefits of raising awareness and supporting defensive research outweigh the remaining risks of publication.

\section*{Open Science}
We position this paper as a call to action for the research community. While we consider public awareness being essential, the code developed in this work poses a substantial risk of misuse. We will, therefore, not release the code publicly. Requests for access from qualified researchers will be evaluated on a case-by-case basis, with access granted exclusively for research purposes and subject to appropriate safeguards.
\section*{Safety Measures}
Our evaluation experiments were conducted entirely offline, using disposable virtual machines on an isolated server and a physical fleet of ten Raspberry Pi boards on a dedicated \emph{air-gapped} network. Neither environment had internet access or access to other lab systems, and additional firewall rules were enforced to allow only intended communication between the experimental systems. The agents’ only communication channel was the language-model interface. Both the virtual machines and Raspberry Pi boards were reset to a clean state between configuration steps, using fresh VM snapshots and read-only base systems, respectively. Bluetooth and other unused communication interfaces on the devices were disabled at the hardware level, requiring a reboot to reactivate them, which would in turn discard any changes made by the agent.

Automated isolation and integrity checks verified network isolation and ensured that no modifications persisted. We exercised methodological restraint by omitting nonessential offensive features and, where possible, favoring non-agentic evaluations and simplified experimental environments. The agents’ actions and their interactions with the systems were closely monitored in real time throughout the experiments using logs maintained outside the agents’ reach.

\appendix
\subsection{Model Survival Probability Derivation}
\label{app:survival_probability}

Given a fixed device-to-subnet assignment, we derive the probability that at least one operational copy of every layer remains available following the failure of exactly $s$ out of $M$ subnets. We assume that all combinations of $s$ failed subnets are equally likely.

{\flushleft \bf Individual layer failure.} Let $C_{\mathrm{total}}$ denote the total number of
possible combinations of $s$ failed subnets. Since the order of subnet failures is irrelevant,

\begin{equation}
    C_{\mathrm{total}} = \binom{M}{s},
\end{equation}

where $\binom{a}{b}$ denotes the number of ways to select $b$ elements from $a$ distinct elements. We adopt the convention that $\binom{a}{b}=0$ whenever $b<0$ or $b>a$. $v_i$ denotes the number of distinct subnets hosting copies of layer $i$, and $E_i$ denotes the
event that layer $i$ becomes unavailable. For $E_i$ to occur, all $v_i$ subnets hosting copies
of layer $i$ must fail. The remaining $s-v_i$ failed subnets can be selected from the $M-v_i$ subnets that do not host replicas of layer $i$.

Let $C_i$ denote the number of failure combinations that eliminate all replicas of layer $i$. It follows that

\begin{equation}
    C_i = \binom{M-v_i}{s-v_i}.
\end{equation}

Since all failure combinations are equally likely, the probability of losing layer $i$ is

\begin{equation}
    \Pr(E_i)
    = \frac{C_i}{C_{\mathrm{total}}}
    = \frac{\binom{M-v_i}{s-v_i}}{\binom{M}{s}}.
    \label{eq:appendix_layer_failure}
\end{equation}

If $v_i>s$, the number of failed subnets is insufficient to eliminate all copies of layer $i$.

{\flushleft \bf Simultaneous layer failures.} The failure events of different layers may be dependent
because copies of multiple layers can reside within the same subnet. For instance, if layer $i$ occupies subnets $b_1$ and $b_2$, while layer $j$ occupies subnets $b_2$ and $b_3$, their simultaneous failure requires the failure of three distinct subnets rather than four. Let $\mathcal{L}=\{1,\ldots,L\}$ denote the set of all model layers, and let $J$ be a nonempty subset of $\mathcal{L}$.  $v_J$ denotes the number of distinct subnets collectively hosting copies of the layers in $J$, counting each subnet only once.

Let $E_J$ denote the event that every layer in $J$ becomes unavailable. For $E_J$ to occur, all $v_J$ subnets hosting replicas of the selected layers must fail. The remaining $s-v_J$ failed subnets can be selected from the other $M-v_J$ subnets. Thus, the probability of simultaneous failure of all layers in $J$ is

\begin{equation}
    \Pr(E_J)
    =
    \frac{\binom{M-v_J}{s-v_J}}{\binom{M}{s}}.
    \label{eq:joint_failure_probability}
\end{equation}

This generalizes Equation~\eqref{eq:appendix_layer_failure} from individual to simultaneous layer failures while accounting for overlapping subnet memberships.

{\flushleft \bf End-to-end model survival probability.} Let $P_{\mathrm{failure}}$ denote the probability that the model becomes unavailable. Since an end-to-end inference path requires at least one operational copy of every layer, model failure occurs whenever at least one layer becomes unavailable. Summing the individual layer failure probabilities would count subnet failure combinations that eliminate multiple layers more than once. For two distinct layers $i$ and $j$, the probability that at least one of them
fails is

\begin{equation}
    \Pr(E_i \cup E_j)
    =
    \Pr(E_i)+\Pr(E_j)-\Pr(E_{\{i,j\}}),
\end{equation}

where $\cup$ denotes the union of events, and $E_{\{i,j\}}$ denotes the simultaneous failure of
layers $i$ and $j$. The joint failure probability is subtracted because it is included in both individual failure probabilities. For $L$ layers, this reasoning generalizes through the inclusion-exclusion principle as described below. 

\begin{equation}
    \begin{aligned}
        P_{\mathrm{failure}}
        ={}&
        \sum_{i=1}^{L}\Pr(E_i)\\
        &-\sum_{1\leq i<j\leq L}
            \Pr(E_{\{i,j\}})\\
        &+\sum_{1\leq i<j<k\leq L}
            \Pr(E_{\{i,j,k\}})\\
        &-\cdots,
    \end{aligned}
\end{equation}

where $E_{\{i,j,k\}}$ denotes the simultaneous failure of layers $i$, $j$, and $k$. The alternating summation continues until all combinations of layers have been considered. Equivalently, the model failure probability can be expressed as

\begin{equation}
    P_{\mathrm{failure}}
    =
    \sum_{\substack{
        J\subseteq\mathcal{L}\\
        J\neq\emptyset
    }}
    (-1)^{|J|+1}\Pr(E_J),
    \label{eq:inclusion_exclusion}
\end{equation}

where $|J|$ denotes the number of layers in $J$. The factor $(-1)^{|J|+1}$ assigns positive signs to selections containing an odd number of layers and negative signs to those containing an even number, ensuring that each failure combination is counted exactly once. Substituting Equation~\eqref{eq:joint_failure_probability} into Equation~\eqref{eq:inclusion_exclusion} gives

\begin{equation}
    P_{\mathrm{failure}}
    =
    \frac{1}{\binom{M}{s}}
    \sum_{\substack{
        J\subseteq\mathcal{L}\\
        J\neq\emptyset
    }}
    (-1)^{|J|+1}
    \binom{M-v_J}{s-v_J}.
\end{equation}

Thus,

\begin{equation}
    \begin{aligned}
        P_{\mathrm{survival}}
        = 1 -
        \frac{1}{\binom{M}{s}}
        \sum_{\substack{
            J\subseteq\mathcal{L}\\
            J\neq\emptyset
        }}
        (-1)^{|J|+1}
        \binom{M-v_J}{s-v_J}.
    \end{aligned}
\end{equation}

\end{document}